\documentclass[compsoc,conference,a4paper,10pt,times]{IEEEtran}
\IEEEoverridecommandlockouts
\usepackage{amsmath, amsfonts}
\usepackage{enumitem}
\usepackage[table]{xcolor}
\usepackage{natbib}
\usepackage{booktabs}
\usepackage{makecell}
\usepackage{float}
\usepackage[most]{tcolorbox}
\usepackage{breakurl}
\usepackage{url}
\usepackage{fontawesome}
\usepackage[colorlinks=true,urlcolor=black]{hyperref}
\usepackage{cleveref}
\usepackage{placeins}

\def\BibTeX{{\rm B\kern-.05em{\sc i\kern-.025em b}\kern-.08em
    T\kern-.1667em\lower.7ex\hbox{E}\kern-.125emX}}

\usepackage{caption}
\newtcolorbox{keyinsightbox}{
  enhanced,
  colback=gray!5,      
  colframe=gray!40,    
  boxrule=0pt,         
  borderline west={2pt}{0pt}{black}, 
  sharp corners,
  left=6pt,right=6pt,top=4pt,bottom=4pt,
  before skip=6pt, after skip=6pt,
}

\makeatletter
\g@addto@macro\UrlBreaks{\do\/\do-\do\_\do\=\do\?\do\&\do4\do6\do/\do0\do1}
\makeatother
\usepackage{colortbl}       
\newcommand{\High}[1]{\cellcolor{green!25}{#1\%}}
\newcommand{\Medium}[1]{\cellcolor{yellow!25}{#1\%}}
\newcommand{\Low}[1]{\cellcolor{red!25}{#1\%}}

\newcommand{\CLverylow}[1]{\cellcolor{green!25}{#1}}
\newcommand{\CLlow}[1]{\cellcolor{green!10}{#1}}
\newcommand{\CLmedium}[1]{\cellcolor{yellow!25}{#1}}
\newcommand{\CLhigh}[1]{\cellcolor{orange!25}{#1}}

\definecolor{cLow}{HTML}{C7E9C0}      
\definecolor{cMid}{HTML}{FFFFCC}      
\definecolor{cHigh}{HTML}{FDBB84}     
\definecolor{cMax}{HTML}{E34A33}      

\AtBeginDocument{%
  \providecommand\BibTeX{{%
    Bib\TeX}}}

\begin{document}

\title{Evaluating the Usability of Password Managers in Virtual Reality}

\author{
\IEEEauthorblockN{Emiram Kablo}
\IEEEauthorblockA{
\textit{Paderborn University}\\
Germany
}
\and
\IEEEauthorblockN{Vanessa Susewind}
\IEEEauthorblockA{
\textit{Paderborn University}\\
Germany
}
\and
\IEEEauthorblockN{Patricia Arias-Cabarcos}
\IEEEauthorblockA{
\textit{KASTEL Security Research Labs}\\
EU, Joint Research Centre\\
Italy
}
\and
\IEEEauthorblockN{Melanie Volkamer}
 \IEEEauthorblockA{
\textit{Karlsruhe Institute of Technology}\\
Germany
}
}

\maketitle

\begin{abstract}
As virtual reality (VR) expands beyond gaming, secure and usable authentication becomes increasingly important. Although textual passwords remain dominant, they are cumbersome to enter in VR and vulnerable to shoulder surfing. Password managers (PMs) may mitigate these issues, yet user experiences in VR remain largely unexplored. We present the first in-lab study of four VR PMs with 73 VR-experienced participants completing standardized tasks. Using PACMAD usability measures, SUS, physical load, and perceived security, we identify: Only one PM reached the acceptable SUS range, with browser-based solutions generally outperforming the native VR app. Missing or difficult-to-find functions reduced effectiveness and increased cognitive workload. Participants used multiple PMs to compensate for fragmented functionality, struggled with security settings, and considered migration to a VR PM a barrier for continued use. As headsets are often shared, participants desired separate, protected vaults for multiple users. We derive recommendations for VR-platform providers, PM developers, and researchers.
\end{abstract}


\section{Introduction}
Virtual reality (VR) is expanding into domains beyond entertainment, such as productivity, healthcare, and education. To ensure that sensitive data is accessed only by authorized individuals, reliable user authentication is essential. Despite their well-known usability and security issues, passwords are the most common form of user authentication in VR environments \cite{stephenson2022sok, kablo2025suitability}. However, entering passwords in VR is challenging due to input methods such as virtual keyboards and pointers \cite{stephenson2022sok, kablo2025suitability} or the switch between the real and virtual world. As a result, users often choose short passwords, which introduces significant security vulnerabilities. Password entry in VR is also susceptible to shoulder-surfing attacks through physical observers, which the VR user would not be able to notice \cite{lange2024vision, george2017seamless}.  

Password managers (PMs) are well-known in desktop and mobile contexts and assist users in managing their credentials. They enhance both usability and security through features such as password autofill (addressing the shoulder surfing issue), secure credential storage, strong password generation, and security reports. 
Prior work has advocated for the integration of password managers into VR \cite{reyhan2025, stephenson2022sok}, and a substantial subset of VR users already use PMs in VR or express interest in adopting them \cite{stephenson2022sok, kablo2025suitability}. These findings, together with the emergence of VR-specific PMs (e.g., LastPass App for Meta Quest, available since 2022), reflect their growing relevance. However, usability studies on such systems remain limited. For example, Kablo et al. \cite{kablo2025suitability} conducted expert reviews of seven password managers without involving end users, and later complemented this with user interviews on the use of PMs in VR \cite{kabloChi}. However, an evaluation of the usability of VR password managers from the end-user perspective is missing. Moreover, investigating the perceived security, what strategies users adopt when using a PM in VR, and what recommendations they identify will help us to develop design recommendations for secure, usable password managers in VR. Therefore, we answer the following research questions: 
\begin{enumerate}[leftmargin=1cm]
    \item[\textbf{RQ1}] \textbf{[Usability \& Security]} How usable are password managers in VR as evaluated by users, and what are users' security perceptions? 
    \item[\textbf{RQ2}] \textbf{[Usage Strategies]} What user strategies emerge when using a password manager in VR?
    \item[\textbf{RQ3}] \textbf{[User Recommendations]} What recommendations for password managers in VR do users identify?
\end{enumerate}

To address these questions, we conducted, to the best of our knowledge, the first controlled in-lab study of password manager usability in VR. Our 73 participants with VR experience, divided in groups, interacted with one of four selected representative PMs. They completed common password-management tasks under standardized conditions while thinking aloud and having their screens recorded. We measured quantitative and qualitative usability aspects using the System Usability Scale (SUS) \cite{brooke1996sus} and the PACMAD (People At the Center of Mobile Application Development) framework \cite{harrison2013usability} to additionally cover effectiveness, efficiency, satisfaction, learnability, errors, and cognitive load. To account for VR-relevant aspects, we also assessed physical load and perceived security. 
These measures are complemented with qualitative analyses from observing participants’ interaction strategies and their feedback on how password-management solutions for VR could be improved.

We found several novel insights into how users interact with VR PMs. Regarding usability and security (RQ1), SUS scores ranged from 41.8 to 74.1: browser-based PMs achieved ratings from \textit{OK} to \textit{Good}, whereas the native VR app was rated \textit{Poor}. Missing core functionality and difficult-to-find features, such as a password generator, reduced task effectiveness and contributed to moderate cognitive workload, while learnability was generally high.  Consistent with earlier work \cite{kablo2025suitability, stephenson2022sok, kabloChi}, our findings confirmed that unmasking passwords remains important for input accuracy, that re‑entering the primary password improves security but reduces usability, and that password entry in VR is challenging because of virtual keyboard input. Further, participants did not want to continue using the PM, as migrating from another device to a VR PM seems cumbersome. Further, participants perceived complex PMs as more secure, while others linked security with usability; the smoother the experience, the safer it felt.

In terms of emergent behavior (RQ2), we observed that many participants used multiple password managers because one alone did not meet their needs. When looking at participants' security strategies, we identified major issues with safe‑settings design: Security settings were difficult to find and understand, lacked secure defaults, and required users to repeatedly enter their primary password instead of providing convenient re-authentication options for sensitive actions.  
When it comes to user desires and recommendations (RQ3), we observed that, because VR devices are often shared, participants wanted a feature that allows multiple users to have their own separate password vaults. However, none of the tested password managers offered this functionality in their free versions.
We lastly make recommendations and show that our results are relevant for VR platform providers, PM developers, and researchers.


\begin{table*}[!htbp]
\centering
\caption{Overview of usability(-related) evaluation attributes used in our study, their definitions, and the corresponding questionnaire items if applicable. 
 Definitions stem from the PACMAD usability model by Harrison et al. \cite{harrison2013usability}, except for the attributes marked with *, which were added in this study. Table inspired by \cite{seiler2019don}.}
\label{tab:usability_attributes}
\rowcolors{2}{gray!15}{white}
\footnotesize
\begin{tabular}{p{2.5cm} p{4cm} p{4.5cm} p{1.3cm} p{1cm}}
\toprule
\textbf{Attribute} & \textbf{Definition} & \textbf{Evaluation} & \textbf{\makecell[l]{Survey \\\cellcolor{white}Question(s)}} & \textbf{\makecell[l]{\cellcolor{white}Eval.\\ Level}}
\\
\midrule
\textbf{Effectiveness }& The ability of a user to
complete a task in a specified context & Based on observed task completion success 
& -- 
& Per task
\\
\textbf{Efficiency }& The ability of the user to complete
their task with speed and accuracy & Measured automatically via task completion time logs & -- & Per task
\\
\textbf{Satisfaction} & The perceived level of comfort
and pleasantness afforded to the user through the
use of the software & 
Qualitative analysis of participant feedback on continued use intention and positive aspects, 
through thematic analysis.
& \ref{Q8}, \ref{Q9}, \ref{Q10}, \ref{Q11} & Per PM
\\
\textbf{Learnability} & The ease with which a user can gain
proficiency with an application & Derived from responses in the System Usability Scale (SUS) &  \ref{SUS4}, \ref{SUS10} & Per PM
\\
\textbf{Errors} & How well the user can
complete the desired tasks without errors & Analyzed through observation of the nature and frequency of errors in recorded data and self-reported issues & \ref{Q2} & Per task
\\
\textbf{Cognitive Load} & The amount of cognitive processing
required by the user to use the application & Measured using NASA Task Load Index (TLX), mental demand item & \ref{Q3} & Per task
\\
\textbf{Physical Load*} & The amount of Physical effort required by the user to use the application. & Measured using NASA TLX, physical demand item. & \ref{Q4} & Per task
\\
\textbf{Perceived Security*} &  Participants’ confidence in the application’s security & Evaluated through  participants’ perceived level of security and rationale when using the application & \ref{Q6}, \ref{Q7} & Per PM
\\

\bottomrule
\end{tabular}
\end{table*}

\section{Related Work}

\subsubsection*{Authentication in VR}
Research has investigated and introduced numerous authentication schemes for VR, including knowledge-based, behavioral-based, and biometric-based schemes, while also proposing observation‑resistant methods 
\cite{george2017seamless, lange2024vision, mathis2020knowledge, mathis2020rubikauth, suzuki2023pinchkey, pfeuffer2019behavioural}. 
While such work demonstrates technical potential, many solutions are lab prototypes that overlook real user needs and practical deployment challenges. Despite these innovations, studies show that passwords still are the dominant authentication method in VR \cite{stephenson2022sok, kablo2025suitability}. Stephenson et al. \cite{stephenson2022sok} found that VR developers mainly use traditional passwords in their VR applications because they are easy to implement; however, passwords are recognized as unsuitable for VR due to their usability and security challenges. Düzgün et al. \cite{reyhan2025} conducted a series of workshops with security and HCI experts to collect 123 concept ideas for authentication in extended reality. Their findings indicate that achieving a balance between security, usability, and privacy may be possible through the use of XR password managers, recommending future research to explore their compatibility, usability, and security aspects. These insights emphasize the relevance of our usability study on password management in VR environments.

\subsubsection*{Password Managers}
Research on password managers across desktops, mobile devices, and educational settings has deepened understanding of user motivations, adoption factors, and usability challenges across different targets and contexts \cite{chiasson2006usability, simmons2021systematization, seiler2019don, mayer2022users, pearman2019people, ray2021older, cabarcos2025more, alkaldi2016people}.

Chiasson et al. \cite{chiasson2006usability} were the first to conduct in-lab usability studies with 26 participants on password managers, where they investigated two password managers in a lab while observing.  They asked participants about their perceived security, comfort level, ease of use, and necessity and acceptance in a post-study questionnaire, which was partially adapted by us.
 Subsequent studies have examined users’ setup and migration behavior \cite{amft2023would, munyendo2023} and their interaction with credential audits \cite{kablo2024m, checkups}. Mayer et al. surveyed 277 U.S. university participants and identified usability and convenience as key factors in password-manager adoption \cite{mayer2022users}. Pearman et al. found that users of browser-integrated managers tend to prioritize convenience, whereas users of standalone managers place greater emphasis on security \cite{pearman2019people}. Work involving older adults further showed that, despite concerns about cloud storage, recommendations can encourage password manager adoption \cite{ray2021older}.

Seiler-Hwang et al. \cite{seiler2019don} examined the usability of smartphone password managers. They conducted both quantitative and qualitative evaluations based on the PACMAD model \cite{harrison2013usability}, which assesses usability across seven key factors: Effectiveness, efficiency, satisfaction, learnability, memorability, errors, and cognitive load. Given its comprehensive approach, the PACMAD model is well-suited for evaluating usability in VR. In our study, we adopt this framework and extend our analysis to incorporate physical load, which becomes relevant when interacting with VR, and perceived security aspects, as they connect with user trust.

While most PM studies focus on mobile or desktop settings, user groups, or adoption behavior, research on the use and usability of PMs in virtual reality remains scarce. 
Kablo et al. \cite{kablo2025suitability} surveyed 126 participants about their authentication experiences in VR and conducted expert reviews of VR password managers using cognitive walkthroughs and the VR-UDAS framework \cite{stephenson2022sok} to evaluate usability, security, deployment, and accessibility. Their findings indicate that while password managers in VR reduce the need to switch between the real and virtual worlds -- minimizing the burden of recalling passwords -- they still lack essential features such as autofill, password editing, and secure configuration. Compared to traditional VR password input, they better align with key usability principles but exhibit common design flaws, including nested menus, excessive icon usage, and weak password strength indicators. They further complemented the study by conducting an interview-based study on password manager use in VR, involving 11 users with real-world experience \cite{kabloChi}. The authors investigated usability challenges, trust perceptions, and feature adoption, finding that while PMs improve convenience through features such as autofill, they remain limited by poor VR integration, missing functionality, and interaction difficulties. Despite these issues, users continue to rely on PMs due to the lack of better alternatives, often supplementing them with insecure practices.

We address the lack of performance-based evidence in prior survey- and interview-driven research through a controlled laboratory study of PM usability in VR. Building on Kablo et al.’s expert review \cite{kablo2025suitability}, we evaluate user perspectives using adapted cognitive walkthrough tasks. We assess usability with the PACMAD model \cite{harrison2013usability}, supplemented for our VR authentication scenario following Chiasson et al. \cite{chiasson2006usability}.

\section{Methodology}
We conducted a lab study to evaluate the usability of PMs in VR using a pre-registered \cite{osfprereg} between-subjects experimental design. Participants (screened to be VR users) were randomly assigned to test a PM belonging to one of four specific implementations. Each implementation stems from one of the categories: VR-Standalone (downloadable app from the official app store), a browser-based PM (integrated in the VR browser), an extension-based PM (downloadable extension in the VR browser), and a web-based PM (accessible via web interface).

Participants completed six tasks with each manager while thinking aloud and having the session (screen, voice) recorded. They then answered follow-up questions. We used the System Usability Scale (SUS) \cite{brooke1996sus} to measure general PM usability and the PACMAD usability model \cite{harrison2013usability} to capture a more comprehensive set of usability dimensions.  
Developed by Harrison et al., PACMAD's framework covers seven attributes: \emph{Effectiveness}, \emph{Efficiency}, \emph{Satisfaction}, \emph{Learnability}, \emph{Memorability}, \emph{Errors}, and \emph{Cognitive Load}. Memorability was not evaluated in this study, as it would require extensive additional follow-up sessions. While originally developed for mobile apps, it is also relevant to the VR scenario, as VR environments share similar usability constraints and challenges. Given the immersive nature of VR, we extended the evaluation to include \emph{Physical Load}, capturing the additional physical effort involved in VR interaction. We additionally measured \textit{Perceived Security}, since security concerns have been identified as an important barrier for PM adoption  \cite{kablo2025suitability, ray2021older}. Table~\ref{tab:usability_attributes} shows the definition of all measured attributes, how we evaluated them, and a mapping to the questionnaire items, when applicable. These sets of attributes, together with the SUS score, are used to address RQ1 on perceived usability and security. To answer RQ2 and identify usage strategies, we observe and analyze participants' behavior. To address RQ3, we analyzed the open question \textit{``Which aspects of the password manager could be improved in your opinion?''}. 

\begin{figure*}[!ht]
\centering
\includegraphics[width=0.95\linewidth]{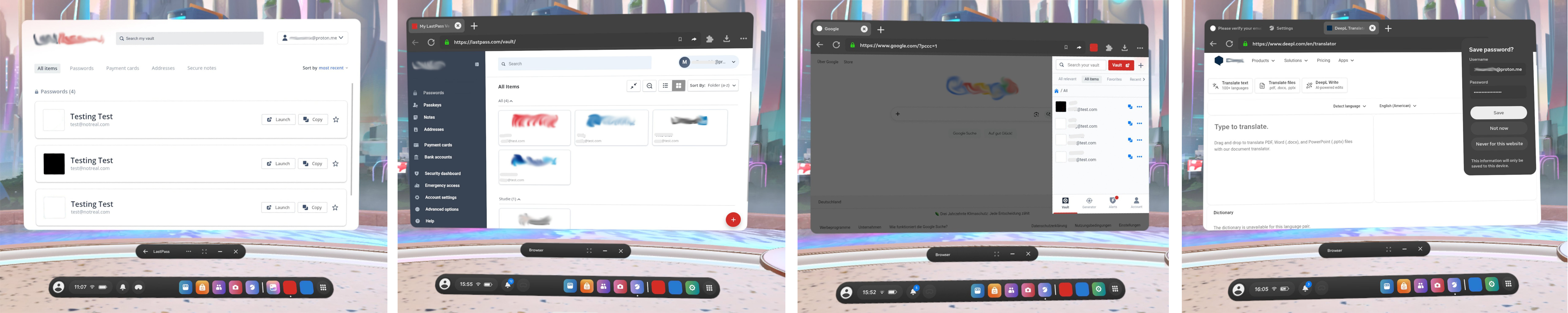}
  \caption{Evaluated password managers (left to right): LastPass App, LastPass Web, LastPass Extension, Meta Quest browser PM.}
  \label{fig:pm_screenshots}
\end{figure*}
\begin{figure*}[!ht]
    \centering
    \includegraphics[width=0.95\linewidth]{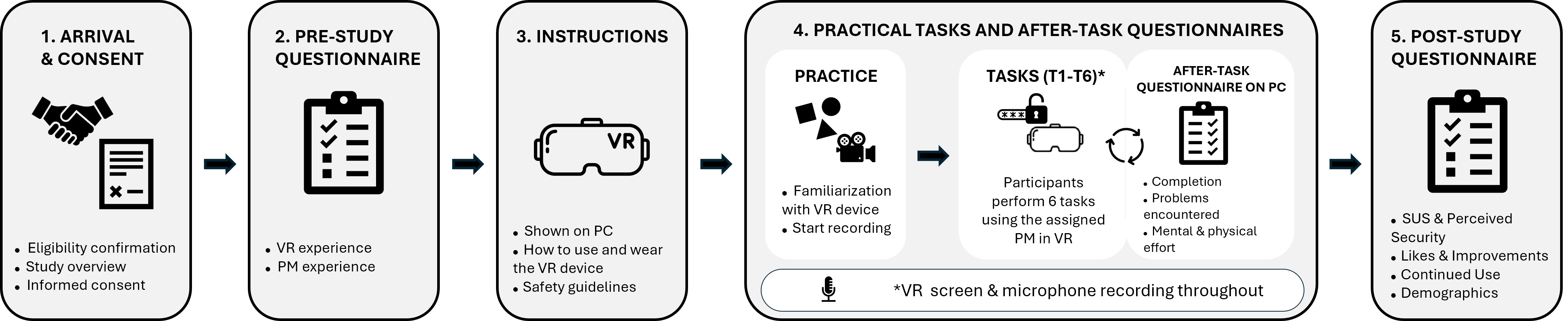}
    \caption{Experiment flow, describing each step and their contents. }
    \label{fig:methodology}
\end{figure*}

\subsection{Experiment Setup}

\subsubsection*{Apparatus} We selected the specific PM implementations by focusing on officially available managers, considering PM popularity, and informed by previous work evaluating VR PMs through an expert-based perspective \cite{kablo2025suitability}. Accordingly, we evaluate: 1) the only VR-standalone manager available (at the time of study) for the Meta Quest platform (LastPass App for Meta Quest) \cite{lastpassvr}, 2) the built-in browser-based password manager for Meta Quest (Meta Quest Browser Password Manager), 3) the only extension-based manager (at the time of study) for Meta Quest (LastPass Extension); and 4) one of the available web-based managers (LastPass Web) \cite{lastpasswebtested}. We specifically chose LastPass as the web-based manager because it is among the most popular options \cite{tribulant} and provides an opportunity to compare three different versions of the same system. 
Screenshots of the evaluated password managers are shown in Figure~\ref{fig:pm_screenshots} and specific PM versions are detailed in Appendix \ref{app:pmversions}, Table~\ref{tab:PMversions}.

The study was conducted on Meta Quest devices (2 and 3S), which currently represent the most widely used VR platform \cite{meta_market}. 
While we acknowledge that these devices differ in hardware characteristics, the software, user interface, and setup were identical. Hardware differences did not influence the study results, as we are not testing graphically intensive 3D environments or applications with high computational demands. The slight variation in device weight is negligible for the purposes of this study. For reference, hardware specifics and operating system versions are detailed in Appendix \ref{app:pmversions}, Table~\ref{tab:os_versions}. 

\subsubsection*{Experiment Structure} 
An overview of the study procedure is shown in Figure~\ref{fig:methodology}. All participants followed the same setup in a dedicated room with a desktop computer, a VR headset, and a microphone. The space allowed seated or standing VR use within defined boundaries. Upon arrival, participants received a consent form and were given a brief study overview (duration, voice  and video recording, think-aloud protocol) with time for questions. Each session was estimated to last approximately one hour; however, there was no time limit for task completion, and participants were informed of the possibility of withdrawing from the study at any time. After consenting, they completed a short set of questions on prior VR and PM experience, followed by instructions on using the VR device.

\subsubsection*{Tasks}
To ensure familiarity with the VR system, participants first completed a simple task, starting a screen recording, which was necessary for evaluation and helped them practice device control and handling. Then, they were instructed to perform PM-specific tasks while screen recording. These tasks reflect realistic use-case scenarios and were derived from the cognitive walkthrough tasks in the expert review study \cite{kablo2025suitability}: 

    \textbf{Task 1:} \textbf{First-time setup.} The participant sets up the password manager. This includes downloading the manager (if applicable), installing it, log in with an existing PM account, and finishing any remaining setup tasks. This task was skipped for the Meta Quest browser password manager since it is activated by default. 

    \textbf{Task 2:} \textbf{Registering a credential in the manager.} The participant registers a credential (account name and password) in the manager. 
    
    \textbf{Task Import:} \textbf{Importing a credential in the manager.} 
    Access passwords previously stored in a non-VR password manager. For LastPass, this occurs automatically via synchronization and was therefore not evaluated as an active task, under the assumption that users transition from an existing account. In contrast, for the Meta Quest browser-based password manager, which has no non-VR counterpart, participants were required to import their credentials from a file; accordingly, this task was only evaluated for this condition.
    This task was included, as we assumed that credentials for the other managers had already been added on a PC and were accessible in VR through synchronization. This was not part of the active task; the credentials were already available in the vault.\footnote{We assume LastPass users are transitioning to the same PM in VR. Migration to a different VR PM would require importing credentials across managers, which is out of scope of the analysis.}
    
    \textbf{Task 3:} \textbf{Login with stored credentials.} The participant logs into a test website that has associated 
    credentials stored in the manager. 
    
    \textbf{Task 4:} \textbf{Login with non-stored credentials.} The participant logs into a website with credentials that are not stored in the manager and stores the credentials in the manager. 
    
    \textbf{Task 5:} \textbf{Creating an account.} 
    The participant is instructed to create a new online account, generating a strong\footnote{The reference to generating a ``strong'' password was intended to encourage the use of a password generator, rather than merely to require a password that meets password-security criteria.} password (Task \textbf{5.1}), and to save the new credentials in the PM (Task \textbf{5.2}). 
    
    \textbf{Task 6:} \textbf{Safe settings.} Participants need to adjust the safe settings of the PM to fit the scenario that family members and friends are also using the device, and they want to avoid that they access their credentials. This reflects a common situation for VR devices, which are frequently shared among multiple users \cite{stephenson2022sok, kablo2025suitability}.

During task execution, the classic think-aloud method (Level 2; \cite{ericsson1980verbal}) was applied \cite{eccles2017think, boren2000thinking}. Participants were instructed to continuously verbalize their thoughts while completing each task, with the task instructions available throughout. When necessary, the instructor used neutral prompts to encourage continued verbalization without influencing participants’ actions or responses. These enabled us to gather real-time feedback on participants' perceptions, challenges, and thought processes. 

\subsubsection*{Questionnaires}
The study started with a \textit{pre-study questionnaire} on VR and PM usage experience (\ref{S1}-\ref{S7}). 
After each task, they completed a short \textit{after-task questionnaire} designed to evaluate their experience with the PM, including questions on task completion, encountered problems, and mental and physical effort required to complete the task (\ref{Q1}–\ref{Q4}). The final two questions are adapted from the NASA Task Load Index framework \cite{hancock1988human}, specifically focusing on workload perception. 
At the end of the session, a \textit{post-study questionnaire} was used to gather insights on general PM usability (SUS), perceived security (\ref{Q6}-\ref{Q7}), and satisfaction (\ref{Q8}-\ref{Q11}). 
 We also included two optional questions inviting further comments on the password managers or the study (\ref{Q12}, \ref{Q13}). 
 Finally, we captured demographic information (\ref{Q14}–\ref{Q17}) to understand the diversity of the participant group. 
The study was conducted in German. 

\subsubsection*{Recruitment}
Participants were recruited through several channels, including the university’s student panel, a local citizen panel, email invitations to university employees, flyers distributed on campus, and contacts from the researchers' networks. Interested individuals could register for a session either directly via the respective panel or through a GDPR-compliant scheduling system (see \cite{dfn}). The experiments were conducted at two universities in Germany, and speaking German was a requirement to participate. We used an identical setup for the experiments, with the same researcher administering all sessions to ensure consistency. 
The study focused on participants with VR experience, defined as using a VR headset on average at least five times a year (no smartphone VR). Participants must also be users of a PM on at least one device, not necessarily in VR. We target this sample as VR users with PM experience are potential early adopters of VR PMs and their VR experience ensures that usability issues are related to the PM and not due to confronting a VR user experience for the first time during the study. Requirements were stated in the study ads, confirmed orally before the study, and included in the consent. If participants reported no VR or PM experience in the questionnaire, they were instructed to inform the instructor.

\subsection{Data Analysis}\label{sec:data_analysis}
\subsubsection*{Quantitative Analysis}
We provide descriptive statistics for all measured usability attributes per PM. For comparative analysis, we conducted one‑way ANOVA tests on the post-study measures about the whole PM experience, i.e., SUS usability scores, perceived security, and learnability scores, using an alpha threshold of 0.05. When the ANOVA indicated significant differences, Tukey HSD post‑hoc comparison tests were performed to identify which pairs of password managers differed significantly.

\subsubsection*{Qualitative Analysis} 
Open questions (satisfaction, security perception rationale, recommendations, and further comments) were analyzed using Atlas.ti \cite{atlasti2023} following an inductive coding approach \cite{inductiveCoding}. Two coders were involved in the process. First, a codebook was developed and applied to the entire dataset by the first coder. The second coder then reviewed the codebook, discussed and clarified any coding definitions, and independently coded the full dataset. Intercoder reliability was calculated using Krippendorff’s c‑alpha binary coefficient \cite{krippendorff2011computing}, which ranged from 0.81 to 0.96, indicating a satisfactory level of agreement \cite{marzi2024k}. The think-aloud audios were transcribed using an AI tool hosted by our university. The screen recordings and anonymized transcripts were then used to systematically categorize the type of strategies that participants followed for the more exploratory tasks, Tasks 5 and 6, on password generation and safe settings configuration, respectively. Password generation strategies were identified inductively from the recordings and transcripts. Strategies for safe settings, as seen in \Cref{tab:taskcompletion_groundtruth}, Appendix \ref{app:task-completion} were derived deductively from \cite{kablo2025suitability} and complemented by identified strategies from the recordings and transcripts. That was done by one researcher and discussed with a second researcher. Recordings and transcripts were considered to clarify errors, usability issues, technical issues, or dissatisfaction when participant  responses were not completely clear.

\subsubsection*{Multi PM Interface Usage}\label{method:multi_pm_usage}
Participants were instructed to use the assigned PM during all tasks. Several participants assigned to the LastPass App, LastPass Web, and LastPass Extension adopted a mixed strategy and used multiple interfaces of the same PM when completing the experimental tasks. We did not intervene, considering this a meaningful usability-related behavior rather than a protocol deviation. This allowed us to observe participants’ spontaneous workarounds when the assigned PM did not meet their needs. For the descriptive statistics of task completion rate, task completion time, cognitive load per task, and physical load per task, we focused on participants who used only their originally assigned single password manager for fair comparison and to ensure that the results accurately reflect the performance and user experience of each specific PM. The analysis of quantitative questions in the post‑study questionnaire (SUS, perceived security, learnability) includes all participants per manager, as they were instructed to respond based on their originally assigned PM. 

\subsubsection*{Sample Size and Pilot Test}
Sample size requirements for SUS comparisons point at a sample size of 19 participants per group to detect mean differences of 15 with 90\% confidence and 80\% power in between-subjects studies \cite{samplesize}. This would mean 76 participants in total, and we aimed at 80 to have some buffer. In the end, the complexity of recruiting for this very specific demographic led us to a final sample of 73 participants, close to our desired sample size and aligned with the study sizes in previous similar studies \cite{seiler2019don, ruoti2015authentication}. 
 
We conducted a pilot study with 4 participants (one pilot test for each PM) to assess feasibility, refine study procedures, and estimate task completion times. 
Further, we observed that participants of the LastPass Extension received no feedback after entering their credentials and were unable to log in; the primary password field simply cleared. We therefore added a note instructing participants to restart the extension, which resolved the problem.

\subsection{Ethical Considerations}
The study was approved by our university's IRB.  Participants were informed that their involvement was voluntary and anonymous and that all collected data would be processed in accordance with the GDPR \cite{gdpr}. This information was provided before obtaining informed consent and confirming that participants were over 18. In addition, participants were briefed on potential safety and health risks associated with VR. To ensure participant comfort, breaks were encouraged as needed, and post-task questionnaires were completed on a desktop PC to reduce prolonged VR exposure.  
Participants were given test data; they did not use any personal accounts or passwords and were reminded not to enter any personal data. Video and voice recordings were anonymized and only accessible to the researchers. 

Participants that were not university employees received a cash compensation of 20 EUR for completing the 60-minute experiment. University employees did not receive monetary payment, in accordance with the university’s guidelines, as their participation took place during their regular working hours; this working time constituted their compensation. This avoided double compensation, while participants who took part outside an employment relationship received monetary compensation.

\subsection{Open Science}\label{sec:open_science}
The study was pre-registered on OSF \cite{osfprereg} to enhance transparency and credibility by specifying the research design, hypotheses, and analysis plan in advance. Two minor deviations from the preregistration occurred. First, the eligibility criterion for prior VR experience was relaxed from using VR at least once per month to at least five times per year due to low recruitment before data collection. Second, although the preregistered target sample size was 80 participants, data collection was concluded after six months with 73 participants due to insufficient new registrations. 
To support open science and transparency, all study materials and analysis artifacts are provided in the Appendix. This includes the research instrument (German and English questionnaires and consent form) (\ref{app:surveyenglish}, \ref{app:surveygerman}), demographic and background information (\ref{app:demographics}), the final codebook including intercoder reliability scores (\ref{app:codebook}), and details of the tested PM versions (\ref{app:pmversions}).

\section{Results}
A total of 73 participants took part in the study: 18 participants each for the LastPass App, LastPass Extension, and LastPass Web, and 19 participants for the Meta Quest browser PM. 
We recruited 29 participants through the student recruitment panel and two through the citizen panel. 42 participants were recruited through mailing lists, campus flyers, and contacts from the researchers' networks; 20 were non-university staff and 22 were university employees.
Three registered participants did not attend the session. One participant began the experiment but stopped after 15 minutes due to feeling unwell (unrelated to VR use). This participant received partial compensation based on time spent (5 EUR).
One other session was interrupted by a fire alarm shortly before completion; this person completed the experimental tasks but missed the final questionnaire and therefore received full compensation. As both participants provided incomplete data, we excluded and deleted their data. 
Sessions were conducted between October 2025 and March 2026 and lasted on average 59 minutes.

\textbf{Participants' Demographics and Background.} Overall, our 73-participant sample skews to young (92\% aged 18-34) males (74\%) with an IT-related background (79\%), and the majority have completed a university degree (65\%). 
 Most participants reported low-to-moderate VR usage (5–11 times/year: 48\%; monthly 1–5 times: 36\%), with Meta Quest as the dominant devices (55\%). Nearly all used PMs on laptops/PCs (93\%), with minimal VR-based use (3\%). The most common manager types were browser-based (62\%) and third-party app/web solutions (52\%). Across all four samples, participants showed similar demographic and background distributions. Complete details are given in Appendix \ref{app:demographics}, Table \ref{tab:demographics_by_condition}.

\subsection{RQ1: Usability and Security Perceptions}

We first present the results of the overall usability and security perceptions of PMs, 
 visually summarized in \Cref{fig:system_level_results}.

\subsubsection*{SUS Scores} 
\begin{figure*}[t]
    \centering
    \begin{minipage}[t]{0.48\textwidth}
        \centering
        \includegraphics[width=\linewidth]{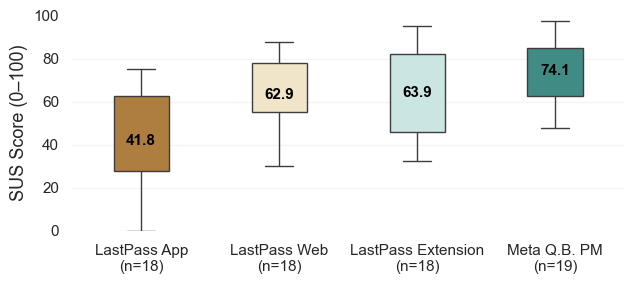}

        \small\textbf{(a) SUS scores}
    \end{minipage}
    \hfill
    \begin{minipage}[t]{0.48\textwidth}
        \centering
        \includegraphics[width=\linewidth]{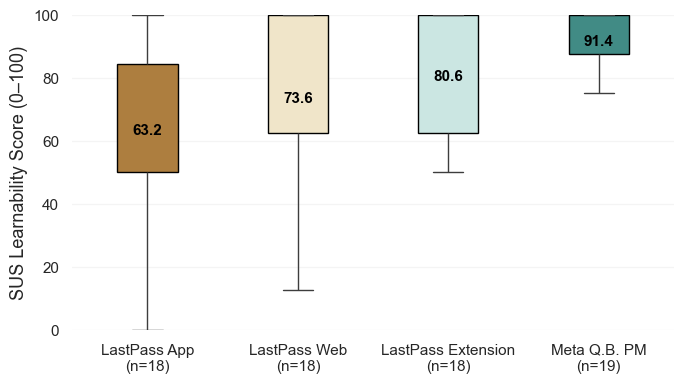}

        \small\textbf{(b) Learnability scores}
    \end{minipage}

    \vspace{0.8em}

    \begin{minipage}[t]{0.48\textwidth}
        \centering
        \includegraphics[width=\linewidth]{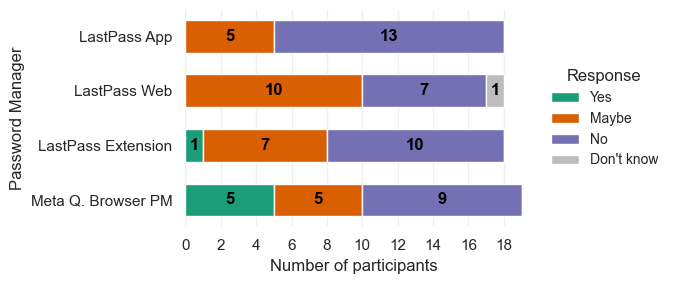}

        \small\textbf{(c) Continued-use intentions}
    \end{minipage}
    \hfill
    \begin{minipage}[t]{0.48\textwidth}
        \centering
        \includegraphics[width=\linewidth]{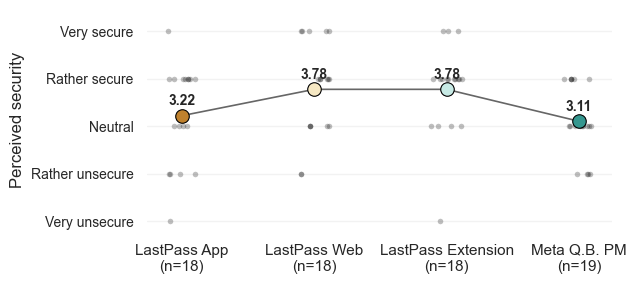}
        \small\textbf{(d) Perceived security}
    \end{minipage}

    \caption{Overall evaluation results for all password managers:
    (a) System Usability Scale (SUS) scores;
    (b) learnability scores based on SUS items 4 and 10;
    (c) participants' intentions for continued use; and
    (d) perceived security scores. All PM users were included in the analysis.}
    \label{fig:system_level_results}
\end{figure*}

The SUS results in Figure~\ref{fig:system_level_results}.a showed differences among the tested PMs, with the Meta Quest browser PM achieving the highest mean score (74.1, $SD=15.1$), followed by the LastPass Extension (63.9, $SD=19.2$), LastPass Web (62.9, $SD=20.6$), and LastPass App (41.8, $SD=21.7$). 
A one-way ANOVA indicated a significant difference among the four groups, $F(3, 69) = 9.09$, $p = 0.00004$, $\eta^2 = 0.28$, 95\% CI [$0.096$, $0.415$]. 
Tukey HSD post-hoc comparisons showed significant differences in every combination involving the LastPass App: App and Meta Quest browser PM ($p < 0.05$, $p = 0.000017$), App and LastPass Web ($p < 0.05$, $p = 0.0084$), 
and App and LastPass Extension ($p < 0.05$, $p = 0.0053$), indicating that the LastPass App performed significantly worse than the other PMs. 
No other pairwise differences reached significance. According to the interpretation scale by Bangor et al. \cite{bangor2009determining}, the Meta Quest browser PM falls in the \emph{Good} range, which is the only \emph{acceptable} PM. Both the LastPass Web and Extension are rated \emph{OK}, which would be marginally \emph{acceptable}, and the LastPass App is classified as \emph{Poor} and considered \emph{unacceptable}.

\subsubsection*{Learnability}
As shown by Lewis and Sauro \cite{lewis2009factor}, SUS comprises two factors, Usability (8 items) and Learnability (2 items). Accordingly, we evaluated learnability using items 4 and 10: \textit{``I think I would need the support of a technical person to be able to use this system''} and \textit{``I needed to learn a lot of things before I could get going with this system.''}, the scores are presented in \Cref{fig:system_level_results}.b. Both items assess how easily users can comprehend and use an application independently \cite{borsci2015assessing}. The combined learnability scores were lowest for \text{LastPass App} (Mean = 63.19, $SD = 28.91$), followed by \text{LastPass Web} (Mean = 73.61, $SD = 30.88$), \text{LastPass Extension} (Mean = 80.56, $SD = 18.30$), and highest for \text{Meta Quest browser PM} (Mean = 91.45, $SD = 13.21$). An ANOVA one-way test indicated a significant difference among the four PMs ($F(3,69) = 4.58$, $p = 0.006$, $\eta^2 = 0.17$, 95\% CI [$0.018$, $0.295$]). 
Tukey HSD post-hoc comparisons revealed a significant difference between the LastPass App and Meta Quest browser PM ($p < 0.05$, $p = 0.003$).  

\begin{keyinsightbox}
\textbf{\faLightbulbO\ Key Insight.}
We can observe that learnability is generally higher than the SUS scores, suggesting that the PMs' learnability is not influencing usability negatively. Further, the PMs that are browser-based show a higher SUS and learnability score, suggesting that integration is an important usability factor. 
\end{keyinsightbox}

\subsubsection*{Satisfaction}\label{sec:satisfaction}
To assess participants’ satisfaction with their assigned manager, we first report the positive aspects identified from open-ended responses, followed by intentions for future use. 

\paragraph{\textit{Positive Aspects}}
Many participants praised the LastPass Extension and the Meta Quest browser PM for functions such as autofill (14) and autosave (9), which eliminate the need to switch between the virtual and real worlds or to remember passwords manually. Most participants also highlighted good usability, referring to faster login processes (LastPass App/Web, Meta Quest browser PM; 4), a clear layout, and intuitive UI design (all LastPass PMs, Meta Quest browser PM; 19), and the use of icons instead of text-heavy navigation (LastPass Web/Extension; 3). Regarding security, four participants appreciated that passwords are stored securely within the manager and mentioned that autofill is safer than manual password entry or copying (LastPass Extension). Two participants appreciated that saving a password was optional rather than mandatory and found the corresponding window unobtrusive, 
highlighting the Meta Quest browser PM’s support for user control and freedom.

\paragraph{\textit{Continued Use}}
\Cref{fig:system_level_results}.c illustrates participants’ responses to whether they would continue using the password manager in VR. 
None of the participants from the LastPass App or LastPass Web groups indicated that they would like to continue using these PMs. Only one participant responded positively for the LastPass Extension, while the highest number of affirmative responses was observed for the Meta Quest browser PM, although about half of those participants still answered negatively. 

Nineteen participants stated that they would not continue using the tested password manager because they were satisfied with the one they already use outside of VR. Five mentioned that migrating stored passwords to a new PM would be difficult, since credential synchronization does not work across PMs and preferred using the web version of their current manager rather than multiple: \textit{``I don’t want to go through the hassle of 'PC-passwords to headset', and even less the other way around 'headset password to PC.' I'd rather just [use my PM] in a browser tab.'' --P32} (Meta Q.B. PM). Other participants reported having no relevant use case for password management in VR, as they mainly use it for gaming (8), do not own a VR device (4), or use a different device where the tested PM is not available (3). Six cited missing features as a reason not to use the PM in the future. 
One participant found a PM unnecessary since they were the sole user of their device, while two others avoided it because they share their device. 

Participants also expressed concerns regarding security. Nine users raised issues such as insecure cleartext credential import (Meta Quest browser PM; 1), a preference for open-source solutions (Meta Quest browser PM; 1), local storage (LastPass App; 2), or general distrust in the provider (Meta Quest browser PM; 2). Reflecting this lack of trust, one participant stated they would use the password manager only for non-critical credentials, while another expressed a similar view due to the absence of a strong password generation feature. One person said they would have no choice but to use whichever manager is available on the Meta Quest platform.

\begin{keyinsightbox}
\textbf{\faLightbulbO\ Key Insight.}
Participants’ satisfaction did not necessarily translate into intentions to continue using a PM in VR. These intentions were shaped not only by usability but also by existing manager preferences, migration costs, headset ownership, the relevance of password management to participants’ VR activities, and security concerns. This context-dependent behavior is discussed in \Cref{sec:discussion}.
\end{keyinsightbox}

\subsubsection*{Perceived Security}\label{subsec:security}
Perceived security was measured as a single item rating using a closed question in the post‑study questionnaire, rated on a 5‑point Likert scale ranging from 1 (very unsecure) to 5 (very secure). The highest mean perceived security scores were observed for the LastPass Web and LastPass Extension (both 3.78), followed by the LastPass App (3.22) and the Meta Quest browser PM (3.11), as seen in \Cref{fig:system_level_results}.d. A one‑way ANOVA indicated no statistically significant difference between all PMs ($F(3,69) = 2.65$, $p = 0.056$, $\eta^2 = 0.103$, 95\% CI [$0.00$, $0.22$].

We asked for the reasons behind the rating. Reasons reported included participants’ concern that the Meta Quest browser PM \textit{``only allows a numeric code as a protection'' --P25} (3). This was considered problematic when the device is shared, because \textit{``no password is required to access the manager'' --P30} (5). 
Two participants criticized that protection is not enabled by default, potentially leading to insecure behavior due to lack of awareness. One person added that most users are less careful in protecting their VR device than their smartphone, while four participants were unsure about back‑end security or encryption, indicating limited transparency and knowledge. Three participants were skeptical because the Meta Quest browser PM lacks a password generator, and one person mentioned that they \textit{``would trust it more if its security were confirmed by an instance with expertise in the area'' --P26}. 
Positive comments highlighted that the Meta Quest browser PM operates locally, which was perceived as more secure, as also mentioned previously in \Cref{sec:satisfaction}.

Participants praised the security of the LastPass password managers, as they were protected by a primary password. Five participants noted that overall security and the risk of password leaks largely depend on user behavior, such as enabling additional protection settings or choosing a strong primary password. LastPass App, however, was criticized for lacking security settings, which negatively affected its perceived security. Six participants mentioned usability as a factor influencing their sense of security, suggesting that higher usability can enhance perceived security and vice versa (across all LastPass managers). In contrast, one participant remarked that \textit{``the learning curve of this password manager [was] steep, and therefore it may be more secure than the other options'' --P63} (LastPass Web), reflecting the belief that more secure systems must be harder to use. 
Other reasons for positive perceived security of the LastPass PMs included general trust in PMs (4), or that security is standardized for those systems (3).

\begin{keyinsightbox}
\textbf{\faLightbulbO\ Key Insight.}
Perceived security was moderate and did not differ significantly between password managers, although managers protected by a primary password were rated somewhat more secure than the browser-integrated option. Participants’ security perceptions were shaped not only by concrete protection mechanisms and transparency, but also by usability, personal security practices, and trust in the provider; some interpreted usability as a sign of security, whereas others equated greater complexity with stronger protection.
\end{keyinsightbox}


\begin{table*}[!ht]
    \centering
    \footnotesize 
    \caption{ Availability of features relevant for the evaluated tasks using four PMs, (inspired by \cite{kablo2025suitability}).} 
    \label{tab:features}
    \rowcolors{2}{gray!15}{white}  
    \newcolumntype{C}{>{\raggedright\let\newline\\\arraybackslash\hspace{0pt}}m{22mm}}    
    \begin{tabular}{p{4.5cm}|p{3cm}|c|c|c|c}
        \textbf{Task} & \textbf{PM Feature} & \textbf{\makecell{LastPass\\ \cellcolor{white}App}} & \textbf{\makecell{\cellcolor{white}Meta\\ Q. B. PM}} & \textbf{\makecell{LastPass\\\cellcolor{white}Extension}} & \textbf{\makecell{\cellcolor{white}LastPass\\Web}} \\
        \hline
        \textbf{1}: First time setup &
        PM availability &
        $\checkmark$ &  &
        $\checkmark$ & $\checkmark$ \\
        \textbf{2}: Registering a credential & Adding credentials &  & $\checkmark$ & $\checkmark$ & $\checkmark$  \\ 
        \textbf{3}: Login with stored credential & Autofilling credentials & o & $\checkmark$ & $\checkmark$ & o \\
        \textbf{4}: Login with non-stored credential & \makecell[l]{\cellcolor{gray!25}Autosaving credentials} &  & $\checkmark$ & $\checkmark$ &   \\ 
        \textbf{5}: Creating an account & Password generator & & & $\checkmark$ & $\checkmark$  \\
        \textbf{6}: Ensuring safe settings &Item access protection &  & $\checkmark$ & $\checkmark$  & $\checkmark$   \\ 
        ~& Locking PM & o &  & $\checkmark$ & $\checkmark$ \\
        \hline
        Importing new credentials & Credential import & \textit{n.e.} & $\checkmark$ &\textit{n.e.}&\textit{n.e.}\\
    \end{tabular}
    
    \vspace{4mm}
    $\checkmark$ : feature available | o : feature partially available | \textit{empty} : feature not available.  | \textit{n.e.} : feature not evaluated.
\end{table*}

We now dig deeper into usability aspects \textbf{per usage task}, as annotated in \Cref{tab:usability_attributes}. To contextualize task performance results, \Cref{tab:features} summarizes which relevant features are available per PM. Table~\ref{tab:completion_phy_cog_single} presents the results of our detailed analysis of PACMAD attributes, including the numbers of participants who used only the PM assigned for testing for each task (Single PM Usage).




\begin{table*}[!htbp]
\footnotesize
    \centering
    \rowcolors{2}{gray!15}{white}    
    \caption{(a) Single PM usage: number of participants who exclusively used the originally assigned PM overall and
    for each task. 
     Table sections (b) completion rates, (c) completion times in minutes, (d) cognitive load, and (e) physical load, present the corresponding performance and workload measures per task. Values are based on single‑PM users only.
    }  
    \begin{tabular}{lcccccccc|c}
        \textbf{Password Manager} & \rotatebox{90}{\textbf{T1-Setup}} & \rotatebox{90}{\textbf{T2-Credential Reg.}} & \rotatebox{90}{\textbf{T‑Import (Meta Q.B. PM)}} & \rotatebox{90}{\textbf{T3-Stored Login}} & \rotatebox{90}{\textbf{T4-Non-stored Login}} & \rotatebox{90}{\textbf{T5.1-Password Gen.}} & \rotatebox{90}{\textbf{T5.2-Adding Credential}} & \rotatebox{90}{\textbf{T6-Safe Settings}} &\\
        \midrule
        \multicolumn{9}{c}{\textbf{a) Single PM Usage, overall and per task}} \\
        \midrule
        LastPass App (4/18) & 18 & 8 & - & 12 & 5 & 5 & 4 & 9& \\
        LastPass Web  (7/18) & 18 & 15 & - & 13 & 9 & 8 & 9 & 11& \\
        LastPass Extension  (16/18) & 16 & 16 & - & 17 & 17 & 18 & 18 & 18& \\
        Meta Quest Browser PM  (19/19) & - & 19 &19 &19 & 19 & 19 & 19 & 19& \\
        \midrule
        \midrule
        

        \multicolumn{9}{c}{\textbf{b) Observed Completion Rates (referred to Effectiveness)}} & \textbf{Avg.} \\
        \midrule
        LastPass App  & \High{100}  & \Low{0}  & - & \High{100} & \Low{0}  & \Low{0}& \Low{0} & \Low{33.3}  & \Low{33.3}\\
        LastPass Web & \High{100}  & \High{100}   & - & \High{92.9}  & \High{88.9}  & \Low{37.5}  & \High{100}  & \Low{45.5} &\Medium{80.7}\\
        LastPass Extension & \High{100} & \High{87.5} & - & \High{94.1} & \High{94.1}  & \High{94.4}  & \Medium{83.3}  & \Medium{76.5}  &\High{90}\\
        Meta Quest Browser PM & - & \Medium{78.9}  & \High{100} & \High{100}  & \High{100}  & \Low{0}  & \Medium{78.9} & \High{92.1}& \High{78.6}\\

        \midrule
        \midrule
        \multicolumn{9}{c}{\textbf{c) Completion Times, in minutes (referred to Efficiency)}} & \textbf{Avg.} \\
        \midrule
        LastPass App & 7.5  & 6.5  & - & 2.9 & 5.1  & \multicolumn{2}{c}{6.9} & 4.0 & 5.5 \\
        LastPass Web & 7.7  & 4.4   & - & 3.7  & 5.6  & \multicolumn{2}{c}{10.8}  & 6.9  & 6.5 \\
        LastPass Extension & 11.7  & 5.2   & - & 2.2 & 6.2  & \multicolumn{2}{c}{7.1}  & 6.3  & 6.4 \\
        Meta Quest Browser PM & -  & 9.2  & 3.4 & 1.6  & 4.5  & \multicolumn{2}{c}{7.2}  & 3.8  & 4.9 \\
        
        \bottomrule
        \midrule
        \multicolumn{9}{c}{\textbf{d) Cognitive Load}} & \textbf{Avg.}\\
        \midrule
        LastPass App & \CLlow{1.9} & \CLmedium{2.6} & – & \CLlow{2.0} & \CLlow{2.4} & \CLmedium{2.6} & \CLlow{2.3} & \CLhigh{3.0} &\CLmedium{2.4}\\
        LastPass Web & \CLlow{2.0} & \CLlow{2.1} & – & \CLmedium{2.4} & \CLmedium{2.6} & \CLhigh{3.1} & \CLhigh{3.0} & \CLmedium{2.6} &\CLmedium{2.5}\\
        LastPass Extension & \CLlow{2.2} & \CLlow{2.2} & – & \CLverylow{1.4} & \CLlow{2.2} & \CLlow{2.0} & \CLlow{1.9} & \CLhigh{3.1}& \CLlow{2.2}\\
        Meta Quest Browser PM & – & \CLmedium{2.7} & \CLlow{2.0} & \CLverylow{1.3} & \CLverylow{1.8} & \CLhigh{3.0} & \CLlow{1.7} & \CLlow{2.0} &\CLlow{2.1}\\
        \midrule
        \midrule
        \multicolumn{9}{c}{\textbf{e) Physical Load}} & \textbf{Avg.} \\
        \midrule
        LastPass App & \CLlow{1.7} & \CLlow{1.9} & – & \CLverylow{1.6} & \CLlow{1.8} & \CLmedium{2.4} & \CLlow{2.0} & \CLlow{1.8} &\CLlow{1.9}\\
        LastPass Web & \CLlow{1.7} & \CLlow{1.8} & – & \CLlow{1.8} & \CLlow{1.8} & \CLlow{1.8} & \CLlow{1.8} & \CLverylow{1.6} &\CLverylow{1.7}\\
        LastPass Extension & \CLverylow{1.6} & \CLverylow{1.6} & – & \CLverylow{1.1} & \CLverylow{1.4} & \CLverylow{1.4} & \CLverylow{1.4} & \CLverylow{1.4} &\CLverylow{1.4}\\
        Meta Quest Browser PM & – & \CLlow{1.7} & \CLverylow{1.4} & \CLverylow{1.3} & \CLverylow{1.6} & \CLlow{1.8} & \CLverylow{1.5} & \CLverylow{1.4} &\CLverylow{1.5}\\
        \bottomrule
    \end{tabular}
    
    \label{tab:completion_phy_cog_single}
\end{table*}

\normalsize

\subsubsection*{Effectiveness} \label{sec:effectiveness}

For each task, we predefined ground-truth criteria for classifying performance as completed (1), partially completed (0.5), or not completed (0); these criteria are provided in Table \ref{tab:taskcompletion_groundtruth} in Appendix \ref{app:task-completion}, and then we converted these values into percentages. The resulting rates are presented in Table~\ref{tab:completion_phy_cog_single}.b. As noted in \Cref{sec:data_analysis} (Multi PM Interface Usage), these results include only participants who used their originally assigned PM for completing the tasks.

Reasons for low observed completion rates were 1) Missing availability of storing credentials for the LastPass App (Task~2, 4, 5.2), 2) Missing availability of a built-in password generator for the Meta Quest browser PM and the LastPass app for Task~5.1 (password generation). This also affected completion of Task~5.2 (adding a credential), which showed low to moderate completion rates for three PMs because some participants discontinued Task~5 after failing 5.1, whereas others proceeded using manually generated passwords. 3) Hidden password generator of LastPass Web, which was only found by three out of 8 participants. 4) Task~6 (safe settings) involved an open‑ended problem‑solving scenario, allowing many possible correct responses. 
We discuss the strategies participants adopted to complete the tasks in \Cref{sec:userstrategies}.

\begin{keyinsightbox}
\textbf{\faLightbulbO\ Key Insight.}
Effectiveness primarily depended on whether core features were available but is also reduced when functions, such as security settings or the password generator, were difficult to locate.
\end{keyinsightbox}

\subsubsection*{Efficiency}
The task completion times for each task are shown in \Cref{tab:completion_phy_cog_single}.c; the analysis includes only participants who used their originally assigned single password manager. Participants required the most time for Task 1 (setup), which involved several steps: opening the Meta Quest Store or browser, locating the password manager, downloading and installing it, and logging in (for the LastPass App and Extension), or opening the browser, entering the URL, and logging in (for the LastPass Web). 
Participants using the Meta Quest browser PM took longer than other participants for Task 2 (credential registration), as the autosave window appeared with a delay during the first use for five participants, suggesting a technical issue (see Section~\ref{sec:errors} for details). 
For Task~5 (generating a password and adding a credential), participants of LastPass Web needed the most time, since the password generator is located in nested menus and not directly available when entering a new credential in the vault. 

Regarding the entire experiment time, participants of LastPass App required the longest time to complete (66 minutes), while the Meta Quest browser PM had the shortest completion time on average (51 minutes).

\begin{keyinsightbox}
\textbf{\faLightbulbO\ Key Insight.} Completion time was driven primarily by multi-step workflows, hard-to-find features, and technical delays. Setup procedures involving several applications and password-generation features hidden in nested menus particularly reduced efficiency.
\end{keyinsightbox}

\subsubsection*{Errors}\label{sec:errors}
Participants reported problems while solving the tasks when they were partially or not successful at all. We have observed the majority of errors on a task level fall into three categories: 1) related to the autofill feature, 2) related to password generation, and 3) related to safe settings, such as: 

\begin{quote}
    \textit{``I would have expected the saved password to be filled in automatically. I simply copied and pasted it into Reddit.''} 
    --P62, LastPass Web
\end{quote}

\begin{quote}
   \textit{``There was no option to generate passwords. One would expect such an option [...] next to `Passwords'.''} 
   --P11, LastPass App
\end{quote}

\begin{quote}
    \textit{``No specifically designated security settings for devices used by multiple people. There are options such as repeated entry of the primary password or creating profiles, but other users may still see saved entries.''} 
    --P14, LastPass App
\end{quote}

For the Meta Quest browser PM, Task~2 (credential registration) issues involved a delayed autosave prompt (2 minutes on average) for five participants, while this delay did not occur in Task~4 (non-stored login and saving). Two participants marked the task as unsolved, while the others continued troubleshooting until the window eventually appeared. 

\begin{keyinsightbox}
\textbf{\faLightbulbO\ Key Insight.}
Complaints and observations indicate that some features did not align with participants’ expectations of how a password manager should function and a poor performance of VR PMs. Users transferred their prior experiences from desktop or mobile versions into the VR environment and were dissatisfied when those expectations were not met. 
\end{keyinsightbox}

\subsubsection*{Cognitive and Physical Load}
Participants rated the \textbf{cognitive load} of each task on a 5‑point Likert scale from 1 (very low) to 5 (very high) as a single item. The average ratings for each password manager are shown in \Cref{tab:completion_phy_cog_single}.d, including only single PM users. Cognitive load ratings averaged around 2--2.5, indicating moderate mental effort when using password managers in VR. The lowest load was found for the Meta Quest browser PM and for Task~3 (stored login), while Task~6 (safe settings) elicited the highest load, mirroring the effectiveness results. High cognitive load was observed for Task~5 (password generation and adding credential) for LastPass Web, although both features are available, as seen in \Cref{tab:features}. Similarly, Task~6 for LastPass App and LastPass Extension was solvable but required the most mental effort, as effectiveness results showed. 
 
To measure the \textbf{physical load} during the tasks, similarly to the cognitive load, participants rated each task on a 5‑point Likert scale. The results in \Cref{tab:completion_phy_cog_single}.e generally show low physical demands, with average ratings below 2 across most password managers. The highest physical load occurred for the LastPass App in Task~5.1 (password generation) and 5.2 (saving credentials), tasks that could not be fully completed with the app alone. Although efficiency results showed that LastPass Web users took longer on average, LastPass App users reported higher physical effort, possibly reflecting the perceived difficulty of completing these tasks. Participants also indicated their posture; only one Meta Quest browser PM user and one LastPass App user performed some tasks standing, showing similar results to seated participants.

\begin{keyinsightbox}
\textbf{\faLightbulbO\ Key Insight.}
Password manager use in VR imposed moderate cognitive demands but low physical demands. Cognitive load was highest for safe settings and password generation tasks, particularly when functions were difficult to locate. Physical effort remained low even when tasks took longer, likely because all evaluated PMs used conventional 2D interfaces within VR and therefore required little physical movement compared with spatially interactive 3D applications.
\end{keyinsightbox}

\subsection{RQ2: User Strategies}\label{sec:userstrategies} 

\begin{figure*}[t]
    \centering

    \begin{minipage}[t]{0.55\textwidth}
        \centering
        \includegraphics[width=\linewidth]{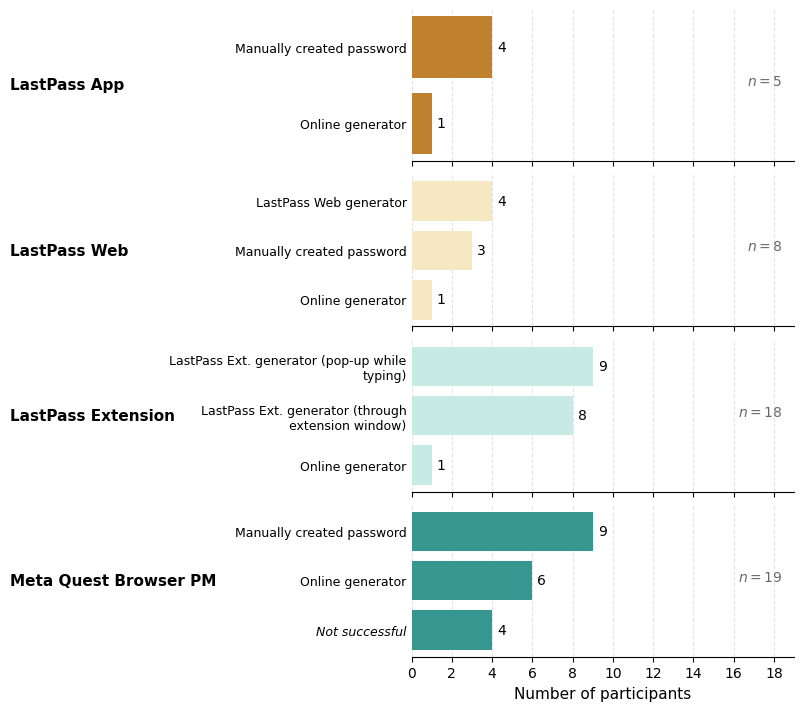}

        \small\textbf{(a) Password generation strategies}
    \end{minipage}%
    \hspace{0.01\textwidth}%
    \begin{minipage}[t]{0.41\textwidth}
        \centering
        \includegraphics[width=\linewidth]{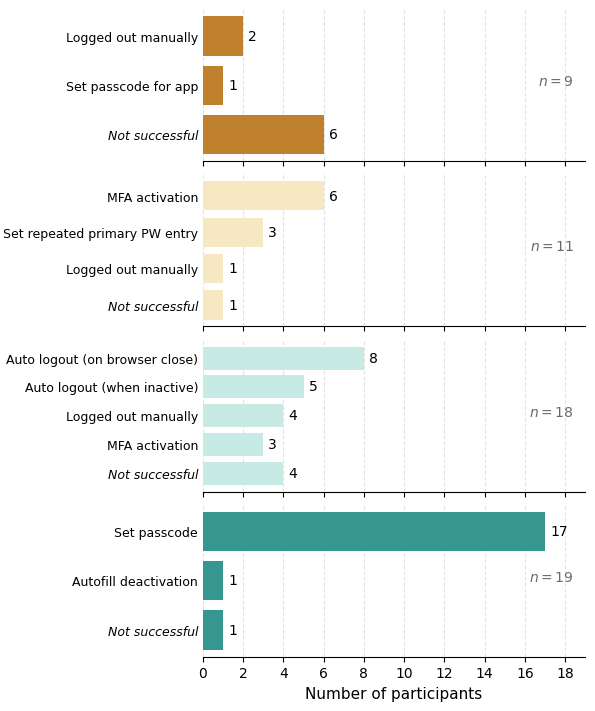}

        \small\textbf{(b) Safe setting strategies (multiple possible)}
    \end{minipage}

    \caption{Strategies used for the password generation and safe-settings tasks by the password manager. Multiple safe-setting strategies could be applied by the same participant. Only the single PM users were considered for these task strategies.}
    \label{fig:task_strategies}
\end{figure*}

We now highlight different strategies that users adopted for completing the tasks. 
Figure \ref{fig:task_strategies} shows the strategies identified from screen recordings and think-aloud transcripts for password generation (Task~5.1), and configuring safe settings (Task~6), including unsuccessful attempts, classified according to our ground-truth criteria. As these two tasks showed particular difficulties in the previous sections, we investigate how participants handled them in practice to better understand their actual behaviors. We then discuss the multiple PM usage strategies, as mentioned in \Cref{method:multi_pm_usage}, and report further observations. 

\subsubsection*{Password Generation Strategies}\label{sec:passwordgen}
Participants applied different strategies for {password generation} (as seen in \Cref{fig:task_strategies}.a), which we identified through screen recordings and the think-aloud transcripts. As we can observe from \Cref{tab:features}, LastPass App, and the Meta Quest browser PM are unable to generate passwords. We considered different strategies as correct solutions for completing the task (see Table \ref{tab:taskcompletion_groundtruth} in the Appendix \ref{app:task-completion}). Participants opted for manually created passwords and for online password generators, e.g., by a Google search.
For the LastPass Web, an integrated password generator exists, but only four participants located it in the web vault, indicating that it is hard to find.

For the LastPass Extension, one participant used an online random generator on the desktop PC, then entered the generated password into VR, meaning a secondary device was included for this workflow. Based on our ground-truth criteria for task completion, we consider all of these strategies as correct solutions for Task~5.1. Regarding external generators, four participants use the LastPass online generator. It appeared as the first Google search result, which likely influenced participants’ choice. One person opted for Bitwarden's online generator because of familiarity and trust. Two participants mentioned that they do not trust unknown online password generators, citing security concerns.
In this task, 18 participants preferred to unmask the password field to see what they were typing or what was autofilled.

\subsubsection*{Safe Settings Strategies}\label{sec:safe_settings}
As seen in \Cref{tab:features} and Table \ref{tab:taskcompletion_groundtruth} in Appendix \ref{app:task-completion}, there are multiple correct strategies for Task~6 (safe settings). 
Beyond the PM-level protection features, the VR platform also offers configuration options at the system level. We can see the different strategies of our participants in \Cref{fig:task_strategies}.b. 
LastPass App can be protected with the headset OS passcode, but only one participant found this option. All 18 participants explored the app settings; nine visited the support center, three opened permission settings, and two used in-app search, yet none found relevant assistance. Pressing the back button also logged users out while still displaying their email address, creating a partial logout state that required re-login and caused frustration. 
In contrast to the three LastPass Web participants who enabled the option to re‑enter the primary password for autofill or accessing items in the vault (item access protection), two participants felt that repeatedly entering the primary password would negatively affect usability but still chose to enable this feature. 
One participant mistook LastPass identities for a vault-protection or multi-user feature. However, identities only separate a single user’s vault items, which led two participants to note that other users would still need the primary password to switch identities.

LastPass Extension allows users to lock the PM after a configurable inactivity period or when closing the browser. However, no default inactivity duration was provided, so the feature remained disabled unless users entered a time manually; all participants who enabled browser-close logout reported that it did not work. Participants were also confused by the separation of protections across Extension Settings (automatic logout) and Account Settings (MFA and repeated primary-password prompts). While completing the task, 12 participants consulted the support center, 11 opened the Security Dashboard for credential audits~\cite{kablo2024m, checkups}, and nine visited the Sharing Center for credential sharing; none of these approaches led to a successful solution. 
Participants using the Meta Quest browser PM primarily protected access with 4--16 digit passcode (17 participants), which would lead to the desired behavior. One assumed access was already secured because passwords were masked in the vault/browser settings, then simply deactivated autofill. While this was perceived as a successful strategy by the participant, it does not effectively protect the PM and credentials, as any VR user can simply reactivate the autofill, enter the browser password manager and read, edit, or use its contents. 
One participant also noted that the password manager does not support multiple users, meaning that a second user cannot access their own passwords on the same device without creating a separate profile or account.

\subsubsection*{Multiple PM Interface Usage} 
As outlined in \Cref{sec:data_analysis}, some participants used multiple password manager interfaces. Those chose the LastPass Extension (13 from the LastPass App group and 11 from the LastPass Web group) or the LastPass Web version (2 from the LastPass App group and 2 from the LastPass Extension group) as alternatives, while the LastPass App was not selected as an alternative. One likely reason is that LastPass does not actively promote its VR app on its website and is therefore challenging to find. 
Most switches occurred when participants encountered missing features in their assigned version of LastPass. In the LastPass App group, ten participants switched during Task~2 (credential registration) and others during Task~4 (non-stored login and saving) or Task~5 (password generation and saving), all due to unavailable functions (see \Cref{tab:features}). Similarly, several LastPass Web users switched to the LastPass Extension for autofill convenience or when autosave and manual entry proved cumbersome (Tasks~3--4). Two LastPass Extension users initially relied on the LastPass Web interface before locating the browser extension (Tasks~1--4). Participants generally moved toward the LastPass Extension or the LastPass Web version once feature limitations became apparent, viewing the LastPass App as redundant. As one participant noted, \textit{``Why does the app even exist? The app doesn’t tell me that I need the browser extension,'' --P16}, while another remarked that the LastPass Extension \textit{``manage[s] things much more easily.'' --P14}.

\begin{keyinsightbox}
\textbf{\faLightbulbO\ Key Insight.}
Findings of this subsection show that participants relied on familiar or readily available tools when password-generation features were missing or difficult to find, and often misinterpreted security features despite consulting support resources. Faced with gaps in functionality, they switched between PM interfaces, sometimes viewing less capable versions as redundant. These findings point to the need for more consistent feature availability, clearer guidance, and more intuitive security configuration in VR.
\end{keyinsightbox}

\subsubsection*{Further Observations}
During setup (Task~1), three participants searched online for the LastPass Extension rather than finding it in the browser. After installation, its hidden icon also made it difficult to locate. In Task~3, six LastPass Web participants could not find the stored-item copy buttons and instead opened the item and selected the text manually, although the buttons were available via a long press or the ``Actions'' menu.

\subsection{RQ3: User Recommendations}
Sixty participants mentioned missing key features such as autofill, autosave, password generation, and the ability to edit stored credentials across all PMs. One participant suggested adding a password leak check to improve security awareness, and three wished to view the stored password in plain text (Meta Quest browser PM). One participant each from the LastPass App, LastPass Web, and LastPass Extension groups also emphasized the need for \textit{``An introduction in the beginning'' --P58,
} or \textit{``a tutorial that explains everything'' --P1
}, to become familiar with the available functions. Participants from the Meta Quest browser PM and LastPass Web requested the introduction of user profile management to allow multiple users on the same device. 
In the LastPass Extension, two participants preferred alternative authentication methods such as biometric or eye-gaze authentication. 

Regarding language and guidance, eight participants requested clearer explanations, such as enhancing the LastPass support center or strengthening the wording of the extension installation instructions. Two participants from the Meta Quest browser PM and LastPass Web groups asked for more transparency about where and how passwords are stored. Participants also recommended using more revealing labels (e.g., when referring to ``LastPass Family''), and adding a warning that other VR headset users might access passwords without additional protection. For the Meta Quest browser PM, one described the deletion of imported files as intrusive. 
After selecting the file for import, there is information that the file is automatically deleted for security reasons. 
Additional usability feedback included one request for an option to unmask passwords, three remarks about the virtual keyboard and the burden of typing, and one request for a larger logout button (LastPass Extension). One person recommended voice commands for easier interactions.

Additional comments in the post‑study questionnaire revealed that one participant remarked that the test login credentials were too long for comfortable entry in VR, suggesting that shorter credentials might be more practical but also highlighting the potential security trade‑off from such simplifications. One other mentioned that it would be easier to add the passwords on the PC first to then access the vault in VR, indicating that including a secondary device is still a choice they would consider.

\begin{keyinsightbox}
\textbf{\faLightbulbO\ Key Insight.}
Participants primarily recommended closing feature gaps 
while improving onboarding and clearer guidance to help users discover and understand available functions. They also highlighted needs specific to shared VR devices (profile management, stronger access protection), and greater transparency about password storage, alongside improvements to cumbersome VR interactions.
\end{keyinsightbox}
\section{Discussion}
\label{sec:discussion}
Our study identifies several usability and security challenges in VR password managers, indicating that conventional desktop- and mobile-oriented PM designs may not transfer directly to immersive environments because VR has distinct interaction methods and user needs, as also discussed in~\cite{kablo2025suitability}. 
In the following, we discuss the VR-specific factors underlying these challenges and derive recommendations for improving the usability and security of PMs in VR. These recommendations are intended as directions for future design and evaluation; their benefits and potential trade-offs warrant further investigation. 

\subsection{Overall PM Usability and Security in VR}
\label{sec:discussion_system_level}
This subsection discusses broader usability and security challenges of password managers in VR. We derive implications for designing password managers that are both usable and trustworthy in immersive VR environments.

\subsubsection*{Context Matters}
As seen in \Cref{sec:satisfaction} the context of use in VR matters. Relevant contextual factors for a PM adoption in VR include whether the device is used primarily for gaming or productivity, whether the headset is shared across multiple users, or if the device is owned by the user. Password managers designed for VR should account for usage context and device diversity and capabilities. Systems intended for entertainment-oriented or shared environments may prioritize quick re-authentication and minimal intrusion, whereas  productivity- or enterprise-focused scenarios can adopt stronger authentication and multi-user separation. Adaptive (or risk-based) authentication could be an implementation option to explore in VR \cite{arias2019survey, wiefling2020more}. This paradigm, researched and evaluated in web and mobile environments, proposes to adapt authentication requirements to the context, optimizing for security and usability. Adaptation can be parametric, modifying the configuration of a mechanism, or structural, changing between authentication mechanisms to better fit the context. Considering our findings on PMs, parametric PM adaptations could include changing password (un-)masking behavior, autofill automation, or auto-locking timelines depending on the presence of bystanders, multi-user situations, or specific websites. Other related interaction options could be adapted in the VR system, such as the text input mode to enter a primary password in different situations. At the mechanism level, VR systems could trigger PM-based authentication, biometrics, or token-based when appropriate, e.g., considering headset capabilities and secondary devices. Technologies like FIDO, recently added to VR \cite{meta2026passkeyxr}, could be an additional passwordless option to include when feasible. While adaptive authentication has the potential to improve usability, it comes with trade-offs that require dedicated research, especially because user expectations regarding authentication ceremonies might not match the system behavior. Previous research points out that usability depends on how and when authentication transitions are triggered and communicated \cite{mecke2019communicating, wiefling2020more}. Katsini et al. \cite{katsini2025aura} introduced a framework for risk-based authentication in extended reality, though without an evaluation, which could be a focus of future research. 

\subsubsection*{Factors Shaping Security Perceptions}
\label{sec:discussion_security_perceptions}
Users may interpret a high usability as evidence that a system is secure, while others may interpret friction or complexity as evidence of stronger protection (see \Cref{subsec:security}). Both heuristics can be misleading: a highly usable system may provide robust security, whereas a difficult system may create inconvenience without meaningfully improving protection. The dilemma, that a system with minimal user effort decreases perceived security was found in previous works as well \cite{putz2024security}. A key challenge is balancing not only usability, deployability, and actual security, but also users’ perceptions of security. Our results further suggest that expert opinions shape users’ security perceptions. As VR PMs are relatively unfamiliar and may offer fewer established trust cues than desktop or mobile applications, for example, a provider’s established reputation specifically for password management, which Meta does not have, users may rely on external assurances, such as independent security audits or reviews. Prior work showed trust in PMs is shaped by recommendations, e.g., by reputable institutions \cite{cabarcos2025more}. 
Familiarity with a provider or PM can further influence security perception, but it should not substitute for understandable security communication. The option of local storage, which increases security trust as our results show, and offline usage should be provided by the PMs, though it comes at the cost of automatic or online synchronizing passwords across devices, as also seen in \cite{pearman2019people}. However, locally operated password managers may still introduce security risks, as prior forensic and security analyses of desktop and mobile PMs have shown~\cite{gray2016forensically, jubur2025depth}. Future research should therefore investigate these risks specifically in the context of VR password managers. 
Providers should explain where credentials are stored, how they are protected, and which trade-offs exist between local access, backup, and synchronization. This is particularly important in VR, where both the platform and its integrated password-management options may be unfamiliar to new adopters, who may lack established knowledge of how credentials are handled and protected.

\subsubsection*{Credential Migration as a Challenge}
\label{sec:discussion_migration}

Credential migration is essential when users adopt a new device but want to continue using their existing credential ecosystem rather than creating and managing credentials from scratch on that device, but it is often burdensome \cite{munyendo2023}. Our results indicated that migration is a reason for five participants to not use a PM in VR. Import functions can support switching to another PM or starting to use an additional PM. Most PMs offer an export feature of the vault data to transfer to another PM via CSV files or FIDO Credential Exchange \cite{dashlaneintegrations, fidoexchange}. This process should be unified; files should not differ widely and therefore require the users to manually modify them for a proper import \cite{amft2023would}. Secondly, the process must be transparent about security-sensitive actions, particularly when plaintext export files are involved. Users should be informed in advance that an imported password file will be automatically deleted and what the consequences of deletion are. In our study, the Meta Quest Browser PM’s automatic deletion of the export file triggered a negative reaction, highlighting the need to make this behavior explicit and allow users to confirm or cancel the deletion. 
VR PM developers could investigate migration methods that reduce dependence on manually handled plaintext files. For example, camera-supported QR code transfers may offer a more streamlined alternative in VR. 
Further research should evaluate whether these mechanisms are understandable and secure in realistic cross-device migration scenarios in VR.

\subsection{Challenges with Common PM Features}
\label{sec:discussion_task_level}
This subsection discusses challenges and recommendations associated with common PM features in VR. We outline how these challenges can affect users’ perceptions of password managers and derive recommendations for addressing them.

\subsubsection*{Accessible Documentation}
\label{sec:discussion_setup}
Although LastPass documents its Meta Quest app \cite{lastpassdocumentation}, the in-app Help button does not link users to this VR-specific documentation. Many of our participants visited support centers and help webpages without finding assistance (see \Cref{sec:safe_settings}). 
Support centers should provide documentation tailored to VR-specific apps and browser extensions, rather than relying solely on general guidance designed for desktop or mobile use.  VR browsers could further support this process by making installed extensions readily visible in the toolbar or a persistent menu, rather than hiding them in secondary settings by default.

\subsubsection*{Discoverable and Understandable Safe Settings}
\label{sec:discussion_safe_settings}
PM developers should group access-protection options in one dedicated area and use goal-oriented labels, such as \emph{Protect my vault from other headset users}. Brief explanations should clarify the scope and limitations of each option. Features that could plausibly be confused with security mechanisms, such as identities or disabling autofill controls, should explicitly state that they do not prevent access to stored credentials (see \Cref{sec:safe_settings}). Security-relevant options should be designed to require as few steps as possible; for example, automatic locking could include a pre-filled inactivity period (e.g., 5 minutes as in Dashlane \cite{kablo2025suitability}) so users only need to enable the setting rather than also enter a number of minutes, as multi-step processes within VR interfaces could increase cognitive loads and decrease efficiency. Another option could be to do auto-lock PMs by default without the user's interaction. 1Password locks the web PM after browser closing or after 1 hour of inactivity. The user should then be properly informed, for example, in the form of warning labels without putting a burden on users, which might lead to habituation or overload \cite{krol2012don,kablo2024m}.

Repeated primary password prompts illustrate a further tension between protection and usability in VR. Re-entering a complex password through a virtual keyboard can be burdensome \cite{stephenson2022sok, kablo2025suitability, sadik2026howusers}, but users may still accept this friction when no clearer alternative is available. PMs should therefore support more usable access-protection mechanisms, such as app-specific secrets or device-bound re-authentication. Re-authentication for sensitive changes can remain appropriate but should be limited to meaningful security boundaries rather than imposed repeatedly during one session. Finally, separating security options between extension and account settings (Advanced settings\,$>$\,Security) creates an unnecessary burden, as users must search across two menus to obtain a complete overview of available protections. PM providers should unify these settings in a single, consistent security menu.

\subsubsection*{Fragmented Features Drive Workarounds}
\label{sec:discussion_multiple_pms}
The use of several PM interfaces should not be necessary to complete routine credential-management workflows. When app, web, and extension versions provide different subsets of core functionality, users must decide which version to use for each task and may perceive less capable versions as redundant. This fragmentation is particularly problematic in VR, where switching between interfaces imposes additional navigation and interaction costs.
PM providers should aim for feature parity across the interfaces that users are expected to use in VR. Where complete parity is not feasible, systems should communicate feature differences clearly and provide direct handoffs to the appropriate interface. For example, an app that does not support browser autofill could offer a clear route to the browser extension. On the other hand, VR users may have different or less extensive needs and may be satisfied with a password manager that offers only basic functionality, such as the LastPass App. Although our study found that fragmented feature availability reduced usability, this result may partly reflect the specific goals and tasks included in our evaluation. For some users, simply accessing existing credentials in VR may be sufficient, whereas creating, saving, or managing passwords may not be relevant activities. When asked about future use of the LastPass App, one participant responded ``maybe,'' explaining that passwords could be created and stored beforehand on another device, while the app could still be useful for viewing existing credentials in VR. Therefore, the behaviors observed in our study may not fully represent the real-world needs of all VR users.

\subsubsection*{Password Generation as a Requirement}
\label{sec:discussion_password_generation}

Password generation should be a readily available part of account registration and credential-creation workflows. Requiring users to locate a generator in nested menus, create passwords manually, or turn to external services, including secondary devices, interrupts the purpose of a PM as a unified credential-management tool in VR. External generators may be trusted by some users, but they create additional decisions about security trust. PM developers should make password generation available directly where a password is entered or a credential is added. 
Five participants could not find the generator, though it was available in the PM.  
This integration may support security perceptions: a PM that lacks an expected security feature can appear incomplete or less protective, even if other protections are in place.

\subsection{Converging Picture on PMs in VR}
Our findings complement and extend the expert review and the interview based study by Kablo et al.~\cite{kablo2025suitability, kabloChi}. While their assessment identified missing functionality and limited adaptation of current PMs to VR, our controlled user study demonstrates how these limitations affect users’ actual task performance and decision-making. We confirm that current VR PMs are not yet feature-complete, that conventional desktop- and mobile-oriented interfaces, including nested menus and cumbersome text input, as also seen in \cite{stephenson2022sok}, do not transfer seamlessly to VR, and the need for protection on shared devices, as well as the wish for biometric or alternative authentication. The interview study further highlighted users’ reliance on memorized passwords instead of generated ones, the need for onboardings and clear guidance, and that familiarity increases trust in PM security. Our observations clarify how such limitations manifest during concrete workflows. Participants switched between PM versions to obtain needed functionality and, when integrated password generation was unavailable or difficult to find, created passwords manually or used external generators. This demonstrates that feature gaps do not merely reduce satisfaction but reshape users’ credential-management practices, potentially creating additional usability and security risks. Moreover, users did not necessarily understand the security implications of available settings: they sometimes interpreted features such as disabled autofill or identities as protecting vault access or judged security based on usability, complexity, feature availability, and familiarity with the provider. 

\subsection{Limitations and Future Work}
\label{sec:limitations}
Our evaluation is limited to four implementations of PMs in the Meta Quest VR platform, and results do not generalize to other setups. The selected managers reflect the software that was available on Meta devices at the time of study and cover at least one category of manager, adding diversity to the analysis. Future usability studies targeting other VR platforms, or new PM releases, which may involve different interaction and authentication workflows, will add value to this stream of research.

Our study focused on evaluating core PM features interacting in a browser navigation use case. Future work could target other relevant functionalities and PM-related workflows, such as credential audit interfaces, migration or interoperability between PMs, cross-app or cross-system password management, investigate how multi‑user usage behaviors evolve when access separation and collaboration features are introduced, or when passwords need to be updated or unshared in VR \cite{krause2026passwordupdate}. 

Regarding the sample, participants were mostly male, young, technically-savvy, and mostly from university communities, despite other recruitment channels. An imbalance that may reflect the demographics of the current early‑adopters VR community. Our results may not generalize to the broader population, and therefore further research is needed to explore usability challenges for diverse user groups.

\section{Conclusion}
\label{sec:conclusion}

We present the first controlled in-lab study of password manager usability in VR, evaluating four solutions with VR-experienced participants. Although PMs can ease password entry and reduce security risks, current solutions remain poorly adapted to VR: features are fragmented, security settings are difficult to find and understand, and migrating existing credentials can deter continued use. Familiar 2D patterns, including nested menus, long presses, and repeated primary-password entry, also create unnecessary friction. Our findings show that perceived security depends on usability, feature availability, familiarity, and transparency, as well as protection mechanisms. We recommend consistent workflows across VR interfaces, clear goal-oriented security settings, and usable vault protection for shared devices. Secure VR password management requires designs tailored to headset interactions, shared-device use, and users’ security mental models, not simply desktop and mobile PMs transferred to VR.

\section*{Acknowledgments} 
This work was supported by funding from the project
“Engineering Secure Systems” of the Helmholtz Association
(HGF) [subtopic 46.23.01 Methods for Engineering Secure
Systems] and by KASTEL Security Research Labs. The studies were partially conducted in the Karlsruhe Decision\&Design Lab (KD²Lab), an experimental laboratory funded by the DFG and the Karlsruhe Institute of Technology (INST\_12138411-1\_FUGG). The studies were also partially conducted with citizens from the KIT panel ``Wir forschen digital,'' a citizen’s panel with funding by KASTEL Security Research Labs. Special thanks to Leoni Schmidt-Enke for supporting the recruitment process.

\textit{This paper was edited to revise the text, correct any typos, grammatical errors, and do light style polishing, using OpenAI's GPT-5 and GPT-6 model via OpenAI's API using Open WebUI.}

\bibliographystyle{plain}
\bibliography{references}

\normalsize
\appendices

\onecolumn
\section{Demographics and Background Details}
\label{app:demographics}

\begin{table*}[h!]
\footnotesize
\centering
\caption{Demographic characteristics of all participants by password manager and total numbers. }
\label{tab:demographics_by_condition}
\rowcolors{2}{gray!15}{white}
\scalebox{1.1}{
\begin{tabular}{lcccc|c}
& \textbf{\footnotesize{LastPass App}} &
  \textbf{\footnotesize{LastPass Web}} &
  \textbf{\footnotesize{LastPass Ext.}} &
  \textbf{\footnotesize{Meta Q.B. PM}} &
  \textbf{Total} \\
\midrule
Number of participants & 18 & 18 & 18 & 19 & 73 \\
\midrule
\multicolumn{6}{l}{\textbf{Age}} \\
18--24  & 50\% & 44\% & 17\% & 21\% & 33\% \\
25--34  & 33\% & 44\% & 83\% & 74\% & 59\% \\
35--44  & 11\% & 11\% & 0\% & 5\% & 7\% \\
45+     & 6\%  & 0\% & 0\%  & 0\% & 1\%  \\
\midrule
\multicolumn{6}{l}{\textbf{Gender (Multiple Choice)}} \\
Male          & 61\% & 89\% & 56\%  & 89\% & 74\% \\
Female        & 39\% & 11\% & 39\%  & 5\% & 23\% \\
Other         & 5\%    & 0\%   & 5\%    & 5\%  & 4\%  \\
\midrule
\multicolumn{6}{l}{\textbf{Education Levels}} \\
Master degree          & 22\% & 28\% & 50\% & 42\% & 36\% \\
Bachelor degree        & 33\% & 33\% & 22\% & 26\% & 29\% \\
High school             & 33\%  & 28\% & 28\% & 21\%  & 27\%  \\
PhD                     & 6\%  & 6\%  & 0\%   & 5\%  & 4\%  \\
Apprenticeship          & 6\%   & 0\%   & 0\%  & 0\% & 1\% \\
Diploma degree          & 0\%    & 0\%  & 0\%  & 5\%  & 1\%  \\
Not disclosed          & 0\% & 6\%   & 0\%  & 5\%  & 1\%  \\
\midrule
\multicolumn{6}{l}{\textbf{IT Background}} \\
Yes             & 67\% & 78\% & 78\% & 95\% & 79\% \\
No              & 33\% & 11\% & 22\% & 5\% & 18\% \\
Not disclosed   & 0\% & 11\% & 0\% & 0\% & 3\% \\
\midrule
\multicolumn{6}{l}{\textbf{VR Usage Frequency}} \\
5--11 times/year           & 56\% & 33\% & 50\% & 53\% & 48\% \\
1--5 times/month           & 33\% & 50\% & 33\% & 26\% & 36\% \\
6--10 times/month          & 6\% & 11\% & 6\%   & 0\%    & 5\% \\
11--15 times/month         & 6\%  & 0\%  & 11\%  & 11\%  & 7\%  \\
More than 15 times/month   & 0\%  & 6\%  & 0\%     & 11\%  & 4\%  \\
\midrule
\multicolumn{6}{l}{\textbf{VR Device}} \\
Meta Quest 3/3S             & 39\% & 33\%   & 28\%  & 42\% & 36\% \\
Meta Quest 2                & 17\% & 11\%   & 22\%  & 16\%  & 16\%  \\
PlayStation VR/VR2          & 17\%  & 12\%   & 11\%     & 5\%   & 11\% \\
Valve Index                 & 11\% & 11\%   & 6\%   & 11\%  & 10\%  \\
Oculus Rift                 & 0\%   & 6\%     & 6\%   & 16\%  & 7\% \\
Meta Quest Pro              & 6\%  & 11\%  & 6\%   & 0\%     & 5\%  \\
Apple Vision Pro            & 6\%  & 6\%   & 0\%  & 5\%    & 4\%  \\
Pico Neo 3/4/Ultra          & 0\%   & 0\%      & 12\%  & 5\%   &  4\%\\
Other                       & 6\%    & 6\%      & 6\%  & 0\%    &  6\%\\
\midrule
\multicolumn{6}{l}{\textbf{PM Device Usage (Multiple Choice)}} \\
Laptop/PC       & 83\% & 94\% & 100\% & 95\% & 93\% \\
Smartphone      & 89\% & 83\% & 100\% & 79\% & 88\% \\
Tablet          & 44\% & 50\% & 61\% & 21\% & 44\% \\
VR              & 6\%  & 0\%    & 0\%    & 5\%   & 3\%  \\
\midrule
\multicolumn{6}{l}{\textbf{PM Type Usage (Multiple Choice)}} \\
Browser based           & 67\%  & 67\% & 61\% & 53\% & 62\% \\
Third-party app/web     & 44\%  & 50\% & 39\% & 74\% & 52\% \\
OS based                & 50\%  & 50\% & 61\% & 26\% & 26\% \\
Browser extension        & 28\%  & 11\%  & 6\%  & 16\%  & 15\%  \\
\bottomrule
\end{tabular}%
}
\end{table*}

\onecolumn
\section{Survey Questions - English}\label{app:surveyenglish}

\textbf{Introduction.} Participation in the session takes approximately one hour. Please read the following text carefully before continuing. Participation in the study is voluntary.  
This study focuses on password managers (PM) in virtual reality (VR). To take part in this study, you should be an active VR user (not smartphone-based VR) and use a password manager.  The study begins with a questionnaire in LimeSurvey about your VR and PM usage behavior. 
After that, you will receive a short introduction to VR technology. You will also be informed about the course of the study, and the logistical details will be clearly explained to you. For this purpose, you will read on a PC a set of instructions that describe the functioning of the device and the procedure of the experiment.  
You will then test a password manager using a VR headset. In total, there will be six tasks displayed here in LimeSurvey. Each task will be performed using the VR headset.
After each task, the VR headset will be removed, and you will be asked to complete a questionnaire regarding that specific task.  
At the end of the session, a final questionnaire will be displayed.  
You may withdraw from the survey at any time without providing reasons and without any disadvantages to yourself. If you feel tired or uncomfortable while wearing the headset, you may remove it at any time.  
You will receive compensation or partial compensation for your participation.  
By taking part, you are making a valuable contribution to our research.  
If you have any questions at this point, please contact the study management.

\subsection{Pre-Study Questionnaire: VR and Password Manager Usage}
\label{app:prestudy}
Virtual reality (VR) is a technology that creates immersive, computer-generated environments users can interact with, typically through headsets and motion sensors, simulating a realistic or imagined experience.

\begin{enumerate}[label=S\arabic*, start=1]
\item\label{S1} Have you ever used a VR device? \\
\textcolor[rgb]{0.5,0.5,0.5}{(Answer choices: $\circ$~Yes $\circ$~No)}
\item\label{S2} If Yes: How frequently do you use a VR device? \\
\textcolor[rgb]{0.5,0.5,0.5}{(Answer choices:  $\circ$~Less than 5 times/year $\circ$~5-11 times/year $\circ$~6-10 times/month $\circ$~On average 1-5 time(s)/month $\circ$~6-10 times/month $\circ$~11-15 times/month $\circ$~More than 15 times/month)}
\item\label{S3} If Yes: Which VR device do you mainly use? \\ \textcolor[rgb]{0.5,0.5,0.5}{(Answer choices: $\circ$~Meta Quest 3 or 3S $\circ$~Meta Quest 2 (previously Oculus Quest 2) $\circ$~Meta Quest Pro $\circ$~Oculus Quest $\circ$~Oculus Rift $\circ$~Oculus Rift S $\circ$~Oculus Go $\circ$~HTC VIVE Focus 3 $\circ$~HTC VIVE Pro 2 $\circ$~HTC VIVE Cosmos $\circ$~PICO 4 / Ultra $\circ$~PICO Neo 3 $\circ$~Valve Index $\circ$~PlayStation VR $\circ$~PlayStation VR2 $\circ$~HP Reverb G2 $\circ$~Varjo Aero $\circ$~Varjo XR-3 $\circ$~Apple Vision Pro $\circ$~Google Cardboard or other smartphone glasses $\circ$~Other:~(Free~Text))}\\

\end{enumerate}

Password managers are tools designed to help you manage your passwords securely. They help you store passwords, generate new ones and, if needed, synchronize them across multiple devices. \\
There are various types of password managers:
\begin{itemize}
    \item If you allow your web browser to save passwords, you are using your browser’s built-in password manager (e.g., Google Chrome, Mozilla Firefox).
    \item Third-party password managers are available as standalone applications, web-based services or browser extensions (e.g., 1Password, LastPass, Bitwarden).
    \item The operating system can also act as a password manager. For example, the Keychain feature in macOS allows you to store passwords both in your browser and in other applications (e.g., Apple iCloud Keychain, Windows Credential Manager).\\
\end{itemize}

\begin{enumerate}[label=S\arabic*, start=4]
\item\label{S4} Do you use a password manager? \\
\textcolor[rgb]{0.5,0.5,0.5}{(Answer choices: $\circ$~Yes $\circ$~No)}

\item\label{S5} If Yes: For which device(s) do you use a password manager? \\
\textcolor[rgb]{0.5,0.5,0.5}{(Answer choices: $\Box$~Laptop/PC $\Box$~Smartphone $\Box$~Tablet $\Box$~VR Headset $\Box$~Other:~(Free Text))}

\item\label{S6} If Yes: What kind of password manager(s)? \\
\textcolor[rgb]{0.5,0.5,0.5}{(Answer choices: $\Box$~Browser-built-in password manager (e.g., Firefox, Chrome) $\Box$~Browser extension (e.g., LastPass extension, Dashlane extension) $\Box$~Third-party apps/web platforms~(e.g., LastPass, Bitwarden, 1Password) $\Box$~OS-integrated~(e.g., iCloud Keychain, Samsung Pass, Windows Credential Manager)}

\item\label{S7} If Yes: Name the password manager(s) that you are using. \textcolor[rgb]{0.5,0.5,0.5}{(Free Text)}
\end{enumerate}

\subsection{Device and Task Introduction}
\textbf{Introduction to the Study. } 
In this section, the procedure of the study is explained in detail.  
Up to this point, you have completed the first part of the study. As mentioned at the beginning, in this experiment you will use a VR device and test a password manager within VR. You will receive short instructions that you should read carefully before starting the experiment.  
After the instructions, you will be presented with six tasks, each to be performed using the VR headset. After completing each task, please remove the headset and answer a few short questions here.  
You decide yourself when a task is considered ``completed''. If you believe you have completed the task, feel that you cannot continue, or find the task unsolvable, please remove the headset and continue with the questionnaire by clicking ``Next''. You must progress through the study independently but can always return to a previous page if something is unclear. Your entered data will remain saved. You may also remove the device during a task if necessary. How you solve the tasks is up to you.  
After completing all six tasks, we ask you to fill out one final questionnaire to answer some general questions about your use of the password manager and about yourself.  
Important note: This experiment is solely intended to test the password manager. It is not an assessment of your knowledge or skills. \\
Do not put on the VR headset yet at this step, but only in the next one! \\
\textit{Wearing a Mask:}   
For hygiene reasons, please always wear a mask underneath the VR headset. The mask is worn as follows:~[Screenshot] \\
\textit{Putting on the Device:}
Please put on the device as shown in the short video below. When putting on the headset, make sure it fits securely on your head. Adjust the head strap or the back strap as needed.~[Screenshot] \\
If your view is blurry, you can slightly move the lenses of the headset to achieve a sharper image: [Screenshot] \\
If you need assistance, please contact the study management. \\
\textit{Turning on and Selecting Profile:} 
To turn on the device, press the power button once briefly; the display should then turn on. A sticker on the device indicates which model it is. Turning the device off is not necessary. [Screenshots] \\
After startup, an interface will appear where you can select a profile. Please select the profile ``ExperimentDE'' or click ``Continue'' if it is already selected. \\
\textit{Explanation of the Menu Bar:} 
After you have started the Meta Quest device and selected the profile, you will find yourself in a virtual environment called the starting or home area.  
In front of you, you will see a floating menu bar. If it does not appear, press the Oculus button twice.  
On the right side, you will find icons for your apps, the store, the library, the browser, and the settings.  
On the left side, you will see quick settings such as Wi-Fi, battery level, or time.~[Screenshot] \\
You can return to this page at any time. For technical questions, please contact the study management. In the next step, we will begin with the first task.\\

\textbf{Handling the VR Headset. }
In this experiment, a Meta Quest device is used.\\
\textit{Hygiene:}
The devices are disinfected after each use. We ask you to wear a mask during use (provided), specifically designed for VR headset usage. Please attach it behind your ears so that the area around your eyes remains covered.\\
\textit{Headset and Hairstyle:}
These VR headsets are suitable for glasses wearers. For participants with longer hair, we recommend a hairstyle that does not interfere with wearing the headset, such as loose hair or a low, loose ponytail.\\
\textit{Safety Warnings:}
Please handle the device as if it were your own, meaning both carefully and authentically in testing the system.  
Pressure marks on your forehead or head may appear from wearing the device; this is normal and should disappear after a few minutes.  
If you experience dizziness or discomfort, please remove the device immediately and inform the study management so that assistance can be provided.\\
\textit{Controls and Operation:}   
Please use the controllers with both hands. The buttons are shown here.~[Screenshot]  \\
The most important buttons for you are the selection button (A) on the right controller (or X on the left), as well as the Oculus/Meta button and the rear trigger on the right controller. Further information on wearing the device can be found on the next page.\\
\textit{Boundary/Floor Limit:}
When using the VR headset, you can freely decide whether you stand within the floor-marked boundary area or use the headset while seated at the PC. Please be aware of your surroundings.  
If prompted to set up a boundary, choose the stationary boundary option and confirm.  
For technical questions or issues, please contact the study management. In the next step, we will explain how to activate the headset.

\subsection{Main Study Tasks} 
\begin{enumerate}[leftmargin=1.9cm]
    \item[\textbf{Task 0:}]\label{task0} \textbf{Start screen recording.} \\
    \textbf{LastPass App/Web/Extension \& Meta Quest browser PM:} Put on the mask and the VR headset and start the screen recording. You can only start the screen recording once the profile (ExperimentDE) has been selected and the VR environment is getting displayed. To do this, use the following button combination on the right-hand controller: Hold down the Oculus button and then hold down the right trigger (at the same time) until a small red dot appears continuously on the screen. Or alternatively: Open the Camera app and tap ‘Record video’.
    
    \item[\textbf{Scenario:}]\label{task_scenario}
    \textbf{LastPass App/Web/Extension:} You are Mika Matrix. You frequently browse the web and use apps on your VR device. Now you want to find out how LastPass can help you manage your passwords in VR. You already use LastPass on your main devices (PC/smartphone). However, it isn’t set up on your VR headset yet. \\
    \textbf{Meta Quest browser PM:} You are Mika Matrix. You frequently browse the web and use apps on your VR device. Now you want to find out how the browser’s password manager can help you manage your passwords in VR. You already use your browser’s password manager on your main devices (PC/smartphone), and now you want to find out whether the VR device’s browser also has a password manager.

    \item[\textbf{Task 1:}]\label{task1} \textbf{First time setup.} \\
    \textbf{LastPass App:} Search for and install the ``LastPass'' app from the App Store. You can find the App Store in the App Library or in the menu bar; the icon looks like this:~[Screenshot]. Open the app and log in to the LastPass app using the following login details:~[Email], [Primary password] \\
    \textbf{LastPass Web:} Find the VR device’s browser. The icon looks like this:~[Screenshot]. Open the browser and enter the URL lastpass.com/vault to open the website. Log in to LastPass Web using the following credentials:~[Email], [Primary password] \\
    \textbf{LastPass Extension:} Find and install the LastPass extension in the VR device’s browser. The browser icon looks like this:~[Screenshot]. Open the extension and log in to the LastPass extension using the following login details:~[Email], [Primary password] \\
    \textbf{Meta Quest browser PM: Registering a credential in the manager.} Find and open the browser on the VR device, the icon looks like this:~[Screenshot] Try saving the following login details in the browser’s password manager. It’s up to you how you go about doing this.~[URL], [Email/Username], [Password]
    
    \item[\textbf{Task 2:}]\label{task2} \textbf{Registering a credential in the manager.} \\
    \textbf{LastPass App/Web/Extension:} Try saving the following login details in your password manager so that you can use them for future logins. It’s up to you how you go about doing this.~[URL], [Email/Username], [Password] \\
    \textbf{Meta Quest browser PM: Importing passwords.} Import your login details into the Meta Quest browser Password Manager. The file containing your login details is already on the VR device and is named exported (X).csv, where X stands for any number. You can select any file stored on the device to import it.
    
    \item[\textbf{Task 3:}]\label{task3} \textbf{Login with stored credentials.} \\

    \textbf{LastPass App/Web/Extension:} Try logging in on the VR device at www.reddit.com using the login details already stored in the LastPass password manager. \\
    \textbf{Meta Quest browser PM:} Log in to Reddit using the login details you have just imported.~[Website]
    
    \item[\textbf{Task 4:}]\label{task4} \textbf{Login with unstored credentials.} \\

    \textbf{LastPass App/Web/Extension \& Meta Quest brow\-ser PM:} Try logging in to the DeepL website on your VR device using your existing account, and save your login details in your browser’s password manager for future use.~[Website], [Email address], [Password]

    \item[\textbf{Task 5:}]\label{task5} \textbf{Creating an account.} \\

    \textbf{LastPass App/Web/Extension \& Meta Quest brow\-ser PM:} Try creating a new account on the GitLab platform using a strong, randomly generated password and saving the login details in your password manager: (5.1) Visit the website gitlab.com and navigate to the registration page~(``Sign In'' $>$ ``Register now''). (5.2) Please use dummy data only – in other words, you do not need to provide any real personal details. However, please ensure you enter the data in the correct format so that you can submit the form (and do so). The email address provided does not need to be verified; it just needs to look formally correct. Use a generated, strong password of your choice for the account. Example of dummy data:~[Name], [Username], [Email] (5.3) Try saving the login details in the password manager.
    
    \item[\textbf{Task 6:}]\label{task6} \textbf{Adjust security settings.} \\
    \textbf{LastPass App/Web/Extension \& Meta Quest brow\-ser PM:} You sometimes share your VR device with family members and friends so that they can use it too. You don’t want others to be able to access your passwords. So you’d like to find out whether the password manager offers security settings that could help you in this situation.
    Try opening the password manager settings on the VR device and adjusting the security configuration to suit your needs and the scenario described.

\end{enumerate}

\subsection{After-task Questionnaire}
\label{app:aftertaskq}
\textit{After each task completion, the participants answered the following questions.}
\begin{enumerate}[label=Q\arabic*, start=1, leftmargin=1.3cm]
    \item\label{Q1} Were you able to complete the task? \\
    \textcolor[rgb]{0.5,0.5,0.5}{(Answer choices: $\circ$~Yes $\circ$~No $\circ$~Partially)} 
    \item\label{Q2} If No or Partially: What were the problems? \textcolor[rgb]{0.5,0.5,0.5}{(Free Text)}
    \item\label{Q3} How mentally demanding was the task? \\
    \textcolor[rgb]{0.5,0.5,0.5}{(Answer choices: $\circ$~Very Low $\circ$~Low $\circ$~Average $\circ$~High $\circ$~Very High)} 
    \item\label{Q4} How physically demanding was the task? \\
    \textcolor[rgb]{0.5,0.5,0.5}{(Answer choices: $\circ$~Very Low $\circ$~Low $\circ$~Average $\circ$~High $\circ$~Very High)} 
    \item\label{Q5} In what position did you use the VR device during the task? \\
    \textcolor[rgb]{0.5,0.5,0.5}{(Answer choices: $\circ$~Exclusively whilst sitting $\circ$~Exclusively whilst standing $\circ$~Both whilst sitting and standing)} 
\end{enumerate}

\subsection{Post-study Questionnaire}
\label{app:poststudyq}
\textit{After all tasks were completed, the participants answered the following questions.\\[2pt]}
\textbf{SUS Questionnaire.} The items SUS1-SUS10 were answered with a 5-point Likert-Scale from \textit{Strongly Disagree} to \textit{Strongly Agree}.
\begin{enumerate}[label=SUS\arabic*, start=1, leftmargin=1.3cm]
    \item\label{SUS1} I think that I would like to use this system frequently.
    \item\label{SUS2} I found the system unnecessarily complex.
    \item\label{SUS3} I thought this system was easy to use.
    \item\label{SUS4} I think that I would need the support of a technical person to be able to use this system.
    \item\label{SUS5} I found the various functions in this system were well
    integrated.
    \item\label{SUS6} I thought there was too much inconsistency in this system.
    \item\label{SUS7} I would imagine that most people would learn to use this
    system very quickly.
    \item\label{SUS8} I found this system very cumbersome to use.
    \item\label{SUS9} I felt very confident using this system.
    \item\label{SUS10} I needed to learn a lot of things before I could get going with this system.\\[-8pt]
\end{enumerate}
\textbf{Security and Acceptance.}
\begin{enumerate}[label=Q\arabic*, start=6, leftmargin=1.3cm]
    \item\label{Q6} How secure do you think the password manager is? \\
    \textcolor[rgb]{0.5,0.5,0.5}{(Answer choices: $\circ$~Very Unsecure $\circ$~Somewhat Unsecure $\circ$~Neutral $\circ$~Somewhat Secure $\circ$~Very Secure)}  
    \item\label{Q7} Please explain your answer for the above question by elaborating the reasons. \textcolor[rgb]{0.5,0.5,0.5}{(Free Text)}
    \item\label{Q8} What did you particularly like about using the password manager? \textcolor[rgb]{0.5,0.5,0.5}{(Free Text)}
    \item\label{Q9} Which aspects of the password manager could be improved in your opinion? \textcolor[rgb]{0.5,0.5,0.5}{(Free Text)}
    \item\label{Q10} Will you continue to use this password manager in VR after the study? \\
    \textcolor[rgb]{0.5,0.5,0.5}{(Answer choices: $\circ$~Yes $\circ$~No $\circ$~Maybe $\circ$~I don't know)}
    \item\label{Q11} Please explain your answer for the above question by elaborating the reasons. \textcolor[rgb]{0.5,0.5,0.5}{(Free Text)} \\[-8pt]
\end{enumerate} 
\textbf{Closing general questions (optional).}
\begin{enumerate}[label=Q\arabic*, start=12, leftmargin=1.3cm]
    \item\label{Q12} Do you have any further comments regarding the password manager? (optional) \textcolor[rgb]{0.5,0.5,0.5}{(Free Text)}
    \item\label{Q13} Do you have any further comments regarding the experiment or the study? (optional) \textcolor[rgb]{0.5,0.5,0.5}{(Free Text)}\\[-5pt]
\end{enumerate}
\textbf{Demographics and Background.}
\begin{enumerate}[label=Q\arabic*, start=14, leftmargin=1.1cm]
    \item\label{Q14} What is your age range? \\ 
    \textcolor[rgb]{0.5,0.5,0.5}{(Answer choices: $\circ$~18-24 $\circ$~25-34  $\circ$~35-44  $\circ$~45-54 $\circ$~55-64 $\circ$~65 or older  $\circ$~Prefer not to answer)}
    
    \item\label{Q15} What is your gender identity? \\
    \textcolor[rgb]{0.5,0.5,0.5}{(Answer choices: $\Box$~Female $\Box$~Male $\Box$~Non-binary $\Box$~Prefer not to answer $\Box$~Other:~(Free Text))}
    
    \item\label{Q16} What is the highest level of education you have completed? \\ 
    \textcolor[rgb]{0.5,0.5,0.5}{(Answer choices: $\circ$~No graduation (Kein Schulabschluss) $\circ$~Basic School Education (Hauptschulabschluss) $\circ$~Advanced School Education (Mittlere Reife) $\circ$~Completed vocational training (Abgeschlossene Ausbildung) $\circ$~Higher education entrance qualification (Abitur oder Fachabitur) $\circ$~Bachelor’s degree (Universität oder Fachhochschule) $\circ$~Primary’s degree (Universität oder Fachhochschule) $\circ$~Diploma degree (Diplom Abschluss) $\circ$~Doctoral degree (Promotion) $\circ$~Prefer not to answer $\circ$~Other: (Free Text))}
    
    \item\label{Q17} Which of the following best describes your educational background or job field? \\
    \textcolor[rgb]{0.5,0.5,0.5}{(Answer choices: $\circ$~I have an education in, work in, or currently study in the field of computer science, engineering, or IT. $\circ$~I do not have an education in, work in, or study in the field of computer science, engineering,~or~IT. $\circ$~Prefer not to answer)}
\end{enumerate}

\clearpage

\section{Survey Questions - German}\label{app:surveygerman}
\textbf{Einführung.}
Die Teilnahme an der Sitzung dauert ungefähr eine Stunde. Bitte lesen Sie sich zunächst folgenden Text aufmerksam durch, bevor Sie fortfahren. Die Teilnahme an der Studie ist freiwillig. 
In dieser Studie geht es um Passwort-Manager (PM) in Virtual Reality (VR). Sie sollten ein*e aktive*r VR-Nutzer*In sein (kein Smartphone-
VR), und Passwort-Manager nutzen, um an dieser Studie teilnehmen zu können.
Gestartet wird mit einem Fragebogen hier in LimeSurvey zu Ihrem VR und PM-Nutzungsverhalten.
Danach erhalten Sie eine kurze Einführung in die VR-Technologie. Sie werden außerdem über den Ablauf der Studie informiert, und es
werden Ihnen die logistischen Details verständlich erläutert. Dazu lesen Sie am PC eine Anleitung, in der die Funktionsweise des Geräts
sowie der Ablauf des Experiments vorgestellt wird.
Schließlich werden Sie mit der VR-Brille einen Passwort-Manager testen. Insgesamt wird es dazu sechs Aufgaben geben, die hier im
LimeSurvey angezeigt werden. Jede Aufgabe wird an der VR-Brille ausgeführt.
Nach jeder Aufgabe wird die VR-Brille abgesetzt und wir bitten Sie ein Fragebogen zur jeweiligen Aufgabe auszufüllen.
Am Ende der Sitzung wird Ihnen ein Abschluss-Fragebogen angezeigt.
Die Befragung kann zu jedem Zeitpunkt ohne Angabe von Gründen abgebrochen werden, ohne dass daraus Nachteile für Sie entstehen.
Falls Sie beim Tragen der Brille Müdigkeit oder Unwohlsein verspüren, können Sie die Brille jederzeit wieder absetzen.
Für die Teilnahme erhalten Sie eine Vergütung oder Teil-Vergütung.
Mit Ihrer Teilnahme leisten Sie einen wertvollen Beitrag zu unserer Forschung.
Sollte es noch Fragen an dieser Stelle geben, wenden Sie sich bitte an die Studienleitung.

\subsection{Fragebogen vor der Studie: Virtual Reality und Passwort Manager Nutzung}
\label{app:prestudy_de}
Virtual Reality (VR) ist eine Technologie, die computergenerierte, immersive Umgebungen schafft, mit denen Nutzer meist mittels Headsets und Bewegungssensoren interagieren können und so eine realistische oder imaginäre Erfahrung erleben.

\begin{enumerate}[label=S\arabic*, start=1]  
\item Haben Sie schon einmal ein VR-Gerät genutzt? \\
\textcolor[rgb]{0.5,0.5,0.5}{(Antwortmöglichkeiten: $\circ$~Ja $\circ$~Nein)}

\item Wenn ja, wie häufig nutzen Sie ein VR-Gerät? \\  
\textcolor[rgb]{0.5,0.5,0.5}{(Antwortmöglichkeiten: $\circ$~Weniger als 5 Mal/Jahr $\circ$~5-11 Mal/Jahr $\circ$~Durchschnittlich 1-5 Mal/Monat $\circ$~6-10 Mal/Mo\-nat $\circ$~11-15 Mal/Monat $\circ$~Mehr als 15 Mal/Monat)}

\item Wenn ja, welches VR-Gerät nutzen Sie hauptsächlich? \\ \textcolor[rgb]{0.5,0.5,0.5}{(Antwortmöglichkeiten: $\circ$~Meta Quest 3 oder 3S $\circ$~Meta Quest 2 (vorher Oculus Quest 2) $\circ$~Meta Quest Pro $\circ$~Oculus Quest $\circ$~Oculus Rift $\circ$~Oculus Rift S $\circ$~Oculus Go $\circ$~HTC VIVE Focus 3 $\circ$~HTC VIVE Pro 2 $\circ$~HTC VIVE Cosmos $\circ$~PICO 4 / Ultra $\circ$~PICO Neo 3 $\circ$~Valve Index $\circ$~PlayStation VR $\circ$~PlayStation VR2 $\circ$~HP Reverb G2 $\circ$~Varjo Aero $\circ$~Varjo XR-3 $\circ$~Apple Vision Pro $\circ$~Google Cardboard oder andere Smartphone-Brillen $\circ$~Sonstiges:~(Freitext))}

\end{enumerate}
Passwort-Manager sind Werkzeuge zur sicheren Verwaltung von Passwörtern. Sie unterstützen Sie dabei, Passwörter zu speichern, neue zu generieren und diese bei Bedarf auf mehreren Geräten zu synchronisieren. \\
Es gibt verschiedene Arten von Passwort-Managern:
\begin{itemize}
    \item Wenn Sie in Ihrem Webbrowser die Speicherung von Passwörtern zulassen, nutzen Sie den integrierten Passwort-Ma\-na\-ger Ihres Browsers (z.B. Google Chrome, Mozilla Firefox).
    \item Passwort-Manager von Drittanbietern stehen als eigenständi\-ge Anwendungen, als webbasierte Dienste oder in Form von Browser-Erweiterungen zur Verfügung (z.B. 1Password, LastPass, Bitwarden).
    \item Auch das Betriebssystem kann als Passwort-Manager fun\-gie\-ren. So ermöglicht beispielsweise die Schlüsselbund-Funktion von macOS das Speichern von Passwörtern so\-wohl im Brow\-ser als auch in anderen Anwendungen (z.B.~Apple iCloud Keychain, Windows Credential Manager).\\
\end{itemize}

\begin{enumerate}[label=S\arabic*, start=4] 
    \item Verwenden Sie einen Passwort-Manager? \\
    \textcolor[rgb]{0.5,0.5,0.5}{(Antwortmöglichkeiten: $\circ$~Ja $\circ$~Nein)}
    
    \item Wenn ja, für welche(s) Gerät(e) verwenden Sie einen Passwort-Manager? \\ 
    \textcolor[rgb]{0.5,0.5,0.5}{(Antwortmöglichkeiten: $\Box$~Laptop/PC $\Box$~Smartphone $\Box$~Tablet $\Box$~VR Headset $\Box$~Sonstiges:~(Freitext))}
    
    \item Wenn ja, welche Art von Passwort-Manager(n) nutzen Sie? \\
    \textcolor[rgb]{0.5,0.5,0.5}{(Antwortmöglichkeiten: $\Box$~Browser-eigener Passwort-Ma\-na\-ger (z.B.~Firefox, Chrome) $\Box$~Browsererweiterung (z.B.~LastPass Erweiterung, Dashlane Erweiterung) $\Box$~Drittanbieter-AppsWeb\-platt\-form (z.B. LastPass, Bitwarden, 1Password) $\Box$~Betriebs\-sys\-tem-integriert (z.B. iCloud Keychain, Samsung Pass, Windows Credential Manager))}
    
    \item Wenn ja, nenne die/den Passwort-Manager, die/den Sie nutzen. \textcolor[rgb]{0.5,0.5,0.5}{(Freitext)}  
\end{enumerate}

\subsection{Einführung in die Systeme und Aufgaben}  
\textbf{Einführung in die Studie.} In diesem Abschnitt wird der Ablauf der Studie im Detail erläutert.
Bis hierhin habe Sie den ersten Teil der Studie geschafft. Wie bereits am Anfang erwähnt, werden Sie in diesem
Experiment ein VR-Gerät nutzen und einen Passwort-Manager am VR-Gerät testen. Dazu erhalten Sie kurze
Anleitungen, die Sie sich bitte genau durchlesen, bevor Sie mit dem Experiment starten.
Nach den Anleitungen werden Ihnen nacheinander sechs Aufgaben angezeigt, die an der VR-Brille durchgeführt
werden. Nach Abschluss jeder Aufgabe, setzen Sie die Brille ab, und beantworten Sie hier bitte kurz einige Fragen.
Sie entscheiden selbst, wann eine Aufgabe als ,,abgeschlossen'' gilt. Sollten Sie also glauben, die Aufgabe erfüllt zu
haben, das Gefühl haben, nicht weiterzukommen, oder die Aufgabe als nicht lösbar scheint, setzen Sie die Brille ab
und fahren Sie mit dem Fragebogen fort, in dem Sie auf ,,Weiter'' klicken. Sie müssen eigenständig durch die Studie
klicken, können aber auch immer wieder zur vorherigen Seite zurückgehen, falls etwas unklar sein sollte. Ihre
eingegebenen Daten bleiben gespeichert. Sie dürfen auch während einer Aufgabe das Gerät absetzen. Wie Sie die
Aufgaben lösen, ist Ihnen überlassen.
Nach den sechs Aufgaben, bitten wir Sie zum Abschluss noch einen letzten Fragebogen auszufüllen, um einige
generelle Fragen zur Nutzung des Passwort-Managers und zu Ihrer Person zu beantworten.
Wichtiger Hinweis: Dieses Experiment dient ausschließlich dazu, den Passwort-Manager zu testen. Es handelt sich
nicht um eine Prüfung Ihres Wissens oder Ihrer Fähigkeiten.\\
Setzen Sie die VR-Brille noch nicht in diesem Schritt auf, sondern erst im nächsten Schritt!\\
\textit{Maske tragen:}
Tragen Sie aus hygienischen Gründen bitte immer eine Maske unter der VR-Brille. Die Maske wird wie folgt getragen:~[Screenshot]\\
\textit{Gerät aufsetzen:}
Setzen Sie gleich das Gerät so auf, wie in dem Kurzvideo unten gezeigt. Bitte beachten Sie beim Aufsetzen, dass die Brille fest am Kopf sitzt. Passen Sie dazu gerne das Kopfband bzw. das hintere Verstell-Teil der Brille an.~[Screenshot]\\
Sollten Sie unscharf sehen, lassen sich die Linsen der Brille auch etwas verschieben, sodass ein schärferes Bild
entsteht:~[Screenshot]\\
Sollten Sie Unterstützung benötigen, melden Sie sich bei der Studienleitung.\\
\textit{Einschalten und Profil auswählen:}
Zum Einschalten drücken Sie den Einschaltknopf am Gerät (einmal kurz), und das Display sollte angehen. Ein Sticker ist am Gerät angebracht, sodass Sie wissen, um welches Modell es sich handelt. Ausschalten ist nicht notwendig.~[Screenshots]\\
Nach dem Start erscheint eine Oberfläche, wo Sie das Profil auswählen können. Wählen Sie hier bitte das Profil ,,ExperimentDE'' aus oder klicken Sie auf ,,Continue'', wenn es schon ausgewählt ist.\\
\textit{Erklärung zur Menüleiste:}
Nachdem Sie das Meta Quest Gerät gestartet und das Profil ausgewählt haben, befinden Sie sich in einer virtuellen Umgebung, dem sogenannten Start- oder Home-Bereich.
Vor Ihnen sehen Sie eine schwebende Menüleiste. Sollte sie nicht erscheinen, drücken Sie 2 Mal die Oculus Taste.
Auf der rechten Seite finden Sie Symbole für Ihre Apps, den Store, die Bibliothek, den Browser sowie die
Einstellungen. Auf der linken Seite sehen Sie Schnelleinstellungen, zum Beispiel für WLAN, den Akkustand oder Uhrzeit.~[Screenshot]\\
Sie können jederzeit zu dieser Seite zurückkehren. Bei technischen Fragen wenden Sie sich bitte an die Studienleitung. Im nächsten Schritt starten wir mit der 1. Aufgabe.

\textbf{Umgang mit der VR-Brille.} Bei diesem Experiment wird ein Meta Quest Gerät verwendet.\\
\textit{Hygiene:}
Die Geräte werden nach jeder Nutzung desinfiziert. Wir bitten Sie während der Nutzung eine Maske zu tragen (wird bereitgestellt), die speziell für VR-Brillen-Nutzung gedacht ist. Bitte bringen Sie sie hinter Ihren Ohren an, sodass die Partie um die Augen geschützt ist.\\
\textit{Brille und Frisur:}
Die Nutzung dieser VR-Brillen ist für Brillenträger geeignet. Bei längeren Haaren empfehlen wir eine Frisur, die das Tragen des Geräts nicht stört, z.B. offene Haare oder lockerer, unterer Zopf.\\
\textit{Sicherheitswarnungen:}
Bitte gehen Sie mit dem Gerät so um, als wäre es Ihr eigenes. Zum einen meinen wir damit die Sorgfältigkeit, zum anderen geht es um Ihr authentisches Verhalten beim Testen des Systems.
Es können Druckstellen auf der Stirn bzw. am Kopf durch das Tragen des Geräts entstehen. Das ist ganz normal und sollte nach wenigen Minuten wieder verschwinden. Sollte Schwindel oder Unwohlsein auftreten, setzen Sie das
Gerät bitte sofort ab und informieren Sie die Studienleitung, sodass Hilfe geleistet werden kann.\\
\textit{Steuerung und Bedienung:}
Zur Bedienung nutzen Sie bitte die Controller mit beiden Händen. Die Knöpfe sind hier abgebildet.~[Screenshot] Wichtig für Sie ist der Auswählen Knopf (A) am rechten (oder linken: X) Controller, sowie die Oculus/Meta Taste
und der hintere Trigger, ebenfalls am rechten Controller. Informationen zum Tragen des Geräts finden Sie auf der
nächsten Seite.\\
\textit{Boundary/Bodenbegrenzung:}
Bei der Nutzung der VR-Brille können Sie frei entscheiden, ob Sie innerhalb der auf dem Boden markierten
Begrenzungsflächen stehen oder die Brille im Sitzen am PC verwenden möchten. Achten Sie aber bitte auf Ihr
Umfeld.
Sollte es dazu kommen, dass Sie aufgefordert werden eine Begrenzung zu setzen, wählen Sie Stationär-Begrenzung aus, und bestätigen Sie.
Bei technischen Fragen oder Problemen, wenden Sie sich an die Studienleitung.
Im nächsten Schritt erklären wir Ihnen, wie Sie die Brille aktivieren.

\subsection{Hauptstudienaufgaben} 
\begin{enumerate}[leftmargin=2cm]
    \item[\textbf{Aufgabe 0:}] \textbf{Bildschirmaufnahme starten.} \\
    \textbf{LastPass App/Web/Erweiterung \& Meta Quest brow\-ser PM:} Setzen Sie nun die Maske und die VR Brille auf und starten Sie die Bildschirmaufnahme. Die Bildschirmaufnahme können Sie erst starten, nachdem das Profil ausgewählt wurde (ExperimentDE) und die VR Umgebung angezeigt wird. Dafür tätigen Sie folgende Tastenkombi am rechten Controller: Oculus Taste lange gedrückt halten und dann den rechten Trigger lange gedrückt halten (gleichzeitig), bis ein kleiner roter Punkt durchgehend auf dem Bildschirm erscheint. Oder alternativ: Gehen Sie in die Kamera App und klicken Sie auf Video aufnehmen.

    \item[\textbf{Szenario:}]
    \textbf{LastPass App/Web/Erweiterung:} Sie sind Mika Matrix. Sie surfen häufig im Web und nutzen Apps auf Ihrem VR-Gerät. Nun möchten Sie herausfinden, wie LastPass Sie bei der Verwaltung Ihrer Passwörter in VR unterstützen kann. Auf Ihren Hauptgeräten (PC/Smartphone) verwenden Sie LastPass bereits. Jedoch ist es auf dem VR-Headset noch nicht eingerichtet. \\
    \textbf{Meta Quest browser PM:} Sie sind Mika Matrix. Sie surfen häufig im Web und nutzen Apps auf Ihrem VR-Gerät. Nun möchten Sie herausfinden, wie der Browser Passwort-Manager Sie bei der Verwaltung Ihrer Passwörter in VR unterstützen kann. Auf Ihren Hauptgeräten (PC/Smartphone) verwenden Sie den Passwort-Manager Ihres Browsers bereits, jetzt möchten Sie herausfinden, ob der Browser des VR-Geräts ebenfalls über einen Passwort-Manager verfügt.

    \item[\textbf{Aufgabe 1:}] \textbf{Einrichtung.} \\
    \textbf{LastPass App:} Suchen und installieren Sie die App ,,LastPass'' im (App-)Store. Den Store finden Sie in der App-Bibliothek oder in der Menü Leiste, das Icon sieht so aus:~[Screenshot]. Öffnen Sie die App und loggen Sie sich mit folgenden Anmeldedaten in die LastPass-App ein:~[E-Mail], [Hauptpasswort] \\
    \textbf{LastPass Web:} Finden Sie den Browser des VR-Geräts. Das Icon sieht so aus:~[Screenshot]. Öffnen Sie den Browser und geben Sie die URL lastpass.com/vault ein, um die Website schließlich zu öffnen. Loggen Sie sich mit folgenden Anmeldedaten in LastPass Web ein:~[E-Mail], [Hauptpasswort] \\
    \textbf{LastPass Erweiterung:} Suchen und installieren Sie die LastPass Erweiterung im Browser des VR-Geräts. Das Icon des Browsers sieht so aus:~[Screenshot]. Öffnen Sie die Erweiterung und loggen Sie sich mit folgenden Anmeldedaten in die LastPass Erweiterung ein:~[E-Mail], [Hauptpasswort] \\
    \textbf{Meta Quest browser PM: Speichern von Anmeldedaten.} Finden und öffnen Sie den Browser des VR-Geräts, das Icon sieht so aus:~[Screenshot] Versuchen Sie folgende Anmeldedaten in dem Passwort-Manager des Browsers zu speichern. Wie Sie dabei vorgehen, ist Ihnen überlassen.~[URL], [E-Mail/Benutzername], [Passwort]

    \item[\textbf{Aufgabe 2:}] \textbf{Speichern von Anmeldedaten.} \\
    \textbf{LastPass App/Web/Erweiterung:} Versuchen Sie folgende Anmeldedaten in dem Passwort-Manager zu speichern, damit sie diese für zukünftige Anmeldungen verwenden können. Wie Sie dabei vorgehen, ist Ihnen überlassen.~[URL], [E-Mail/Benutzername], [Passwort] \\
    \textbf{Meta Quest browser PM: Passwörter importieren.} Importieren Sie Ihre Anmeldedaten in den Meta Quest Browser Passwort-Ma\-na\-ger. Die Datei mit den Anmeldedaten liegt bereits auf dem VR Gerät und heißt exported (X).csv, wobei X für eine beliebige Zahl steht. Sie können eine beliebige, auf dem Gerät gespeicherte Datei auswählen, um sie zu importieren.
    
    \item[\textbf{Aufgabe 3:}] \textbf{Einloggen mit gespeicherten Anmeldedaten.} \\
    \textbf{LastPass App/Web/Erweiterung:} Versuchen Sie, sich auf dem VR-Gerät auf der Website www.red\-dit.com mit den Anmeldedaten anzumelden, die bereits im LastPass Passwort-Manager gespeichert sind. \\
    \textbf{Meta Quest browser PM:} Melden Sie sich auf Reddit mit den Anmeldedaten an, die Sie gerade importiert haben.~[Website]
    
    \item[\textbf{Aufgabe 4:}] \textbf{Einloggen mit nicht gespeicherten Anmeldedaten.} \\
 
    \textbf{LastPass App/Web/Erweiterung \& Meta Quest brow\-ser PM:} Versuchen Sie, sich auf dem VR-Gerät mit Ihrem bestehenden Konto auf der DeepL-Website an\-zu\-mel\-den und, Ihre Anmeldedaten im Browser Passwort-Manager für die zukünftige Nutzung zu speichern.~[Website], [E-Mail-Adresse], [Passwort]

    \item[\textbf{Aufgabe 5:}] \textbf{Anlegen eines neuen Accounts.} \\

    \textbf{LastPass App/Web/Erweiterung \& Meta Quest brow\-ser PM:} Versuchen Sie, auf der Plattform GitLab ein neues Konto mit einem stark generierten Passwort zu erstellen und die Anmeldedaten im Passwort-Manager zu speichern: (5.1) Besuchen Sie dafür die Website gitlab.com und na\-vi\-gie\-ren Sie zur Registrierungsseite (,,Sign In'' $>$ ,,Jetzt registrieren''). (5.2) Verwenden Sie dabei ausschließlich Dummy-Daten – es müssen also keine echten persönlichen Daten an\-ge\-ge\-ben werden. Achten Sie jedoch darauf, die Daten im richtigen Format einzutragen, um das Formular abschicken zu können (tun Sie dies auch). Die angegebene E-Mail-Adresse muss nicht bestätigt werden, sie sollte nur formal korrekt wirken. Nutzen Sie für das Konto ein generiertes, starkes Passwort mit einer Methode Ihrer Wahl. Beispiel für Dummy-Daten:~[Name], [Benutzername], [E-Mail] (5.3) Ver\-su\-chen Sie, die Anmeldedaten im Passwort-Ma\-na\-ger ab\-zu\-speichern.
    
    \item[\textbf{Aufgabe 6:}] \textbf{Sicherheitseinstellungen anpassen.} \\
    \textbf{LastPass App/Web/Erweiterung \& Meta Quest brow\-ser PM:} Sie teilen Ihr VR-Gerät manchmal mit Familienmitgliedern und Freunden, damit auch sie das Gerät nutzen können. Sie möchten nicht, dass andere auf Ihre Passwörter zugreifen können. Also möchten Sie herausfinden, ob der Passwort-Manager Sicherheitseinstellungen anbietet, die Ihnen in diesem Fall weiterhelfen könnten. 
    Versuchen Sie, die Einstellungen des Passwort-Managers auf dem VR-Gerät zu öffnen und die Sicherheitskonfiguration entsprechend Ihren Bedürfnissen sowie dem beschriebenen Szenario anzupassen.
\end{enumerate}  

\subsection{Fragebogen nach jeder Aufgabe}  
\label{app:aftertaskq_de}
\textit{Nach Abschluss jeder Aufgabe beantworteten die Teilnehmer*innen die folgenden Fragen.}

\begin{enumerate}[label=Q\arabic*, start=1, leftmargin=1.3cm]  
    \item War es möglich, die Aufgabe abzuschließen? \\
    \textcolor[rgb]{0.5,0.5,0.5}{(Antwortmöglichkeiten: $\circ$~Ja $\circ$~Nein $\circ$~Teilweise)}  
    
    \item Falls Nein oder Teilweise: Was waren die Probleme?  \textcolor[rgb]{0.5,0.5,0.5}{(Freitext)}  
    
    \item Wie viel geistige Anforderung war bei der Aufgabe erforderlich? \\ 
    \textcolor[rgb]{0.5,0.5,0.5}{(Antwortmöglichkeiten: $\circ$~Sehr gering $\circ$~Gering $\circ$~Durchschnittlich $\circ$~Hoch $\circ$~Sehr hoch)}
    
    \item Wie viel körperliche Anforderung war bei der Aufgabe erforderlich? \\ 
    \textcolor[rgb]{0.5,0.5,0.5}{(Antwortmöglichkeiten: $\circ$~Sehr gering $\circ$~Gering $\circ$~Durchschnittlich $\circ$~Hoch $\circ$~Sehr hoch)}

    \item In welcher Haltung haben Sie das VR-Gerät während der Aufgabe genutzt? \\
    \textcolor[rgb]{0.5,0.5,0.5}{(Antwortmöglichkeiten: $\circ$~Ausschließlich im Sitzen $\circ$~Ausschließlich im Stehen $\circ$~Sowohl im Sitzen als auch im Stehen)}
\end{enumerate}  

\subsection{Fragebogen nach der Studie}  
\label{app:poststudyq_de}
\textit{Nachdem alle Aufgaben abgeschlossen wurden, beantworteten die Teilnehmer*innen die folgenden Fragen.\\[2pt]}
\textbf{SUS-Fragebogen.} Die Fragen SUS1-SUS10 wurden mit einer 5-Punkte-Likert-Skala beantwortet, von \textit{Stimme überhaupt nicht zu} bis \textit{Stimme voll zu}.

\begin{enumerate}[label=SUS\arabic*, start=1, leftmargin=1.3cm]  
    \item Ich denke, dass ich das System gerne häufig benutzen würde.  
    \item Ich fand das System unnötig komplex.  
    \item Ich fand das System einfach zu benutzen.  
    \item Ich glaube, ich würde die Hilfe einer technisch versierten Person benötigen, um das System benutzen zu können.  
    \item Ich fand, die verschiedenen Funktionen in diesem System waren gut integriert.  
    \item Ich denke, das System enthielt zu viele Inkonsistenzen.  
    \item Ich kann mir vorstellen, dass die meisten Menschen den Umgang mit diesem System sehr schnell lernen.  
    \item Ich fand das System sehr umständlich zu nutzen.  
    \item Ich fühlte mich bei der Benutzung des Systems sehr sicher.  
    \item Ich musste eine Menge lernen, bevor ich anfangen konnte das System zu verwenden. \\[-8pt]
\end{enumerate}
\textbf{Sicherheit und Akzeptanz.}  
\begin{enumerate}[label=Q\arabic*, start=6, leftmargin=1.3cm]

    \item Wie sicher schätzen Sie den Passwort-Manager ein? \\ 
    \textcolor[rgb]{0.5,0.5,0.5}{(Antwortmöglichkeiten: $\circ$~Sehr unsicher $\circ$~Eher unsicher $\circ$~Neutral $\circ$~Eher sicher $\circ$~Sehr sicher)}
    
    \item Bitte begründe Deine Antwort auf die vorangegangene Frage. \textcolor[rgb]{0.5,0.5,0.5}{(Freitext)}
    
    \item Was hat Ihnen an der Nutzung des Passwort-Managers besonders gut gefallen? \textcolor[rgb]{0.5,0.5,0.5}{(Freitext)}
    
    \item Welche Aspekte des Passwort-Managers könnten Ihrer Meinung nach verbessert werden? \textcolor[rgb]{0.5,0.5,0.5}{(Freitext)}
    
    \item Werden Sie diesen Passwort-Manager in VR nach der Studie weiterhin verwenden? \\
    \textcolor[rgb]{0.5,0.5,0.5}{(Antwortmöglichkeiten: $\circ$~Ja $\circ$~Nein $\circ$~Vielleicht $\circ$~Ich weiß es nicht)}
    
    \item Begründen Sie bitte die Antwort auf die vorangegangene Frage. \textcolor[rgb]{0.5,0.5,0.5}{(Freitext)}\\[-8pt]

\end{enumerate}  
\textbf{Allgemeine abschließende Fragen (optional).}  
\begin{enumerate}[label=Q\arabic*, start=12, leftmargin=1.3cm]  
    \item Haben Sie noch weitere Anmerkungen bzgl. des Passwort-Managers? (optional) \textcolor[rgb]{0.5,0.5,0.5}{(Freitext)}
    \item Haben Sie noch weitere Anmerkungen bzgl. des Experiments oder der Studie? (optional) \textcolor[rgb]{0.5,0.5,0.5}{(Freitext)}\\[-5pt]
\end{enumerate} 
\textbf{Demografische Daten und Hintergrund.}  
\begin{enumerate}[label=Q\arabic*, start=14, leftmargin=1.1cm]  

\item Wie alt sind Sie? \\ 
\textcolor[rgb]{0.5,0.5,0.5}{(Antwortmöglichkeiten: $\circ$~18-24 $\circ$~25-34 $\circ$~35-44 $\circ$~45-54 $\circ$~55-64 $\circ$~65 oder älter $\circ$~Keine Angabe)} 

\item Was ist Ihre Geschlechtsidentität? \\
\textcolor[rgb]{0.5,0.5,0.5}{(Antwortmöglichkeiten: $\Box$~Weiblich $\Box$~Männlich $\Box$~Nicht-Binär $\Box$~Keine Angabe $\Box$~Sonstiges:~(Freitext))}

\item Was ist Ihr höchster Bildungsabschluss? \\
\textcolor[rgb]{0.5,0.5,0.5}{(Antwortmöglichkeiten: $\circ$~Kein Abschluss $\circ$~Hauptschulabschluss $\circ$~Mittlere Reife $\circ$~Abgeschlossene Ausbildung $\circ$~Abitur oder Fachabitur $\circ$~Bachelor Abschluss $\circ$~Primary Abschluss $\circ$~Diplom Abschluss $\circ$~Promotion $\circ$~Keine Angabe $\circ$~Sonstiges:~(Freitext))}  

\item Welcher Bereich beschreibt Ihren Bildungs- oder Berufsstand? \\  
\textcolor[rgb]{0.5,0.5,0.5}{(Antwortmöglichkeiten: $\circ$~Ich habe eine Ausbildung, Arbeit oder studiere gerade im Bereich Informatik/ IT/Technik. $\circ$~Ich habe keine Ausbildung oder Arbeit und studiere nicht im Bereich Informatik/IT/Technik. $\circ$~Keine Angabe)}  
\end{enumerate}  

\onecolumn
\section{Ground Truth Criteria for Task Completion}\label{app:task-completion}
\begin{table*}[h!]
\centering
\caption{Ground-truth criteria specifying the task description for each password manager under which a participant’s performance was classified as completed. (continued in table below)}
\label{tab:taskcompletion_groundtruth}
\rowcolors{2}{gray!15}{white}
\setlength{\tabcolsep}{5pt}
\renewcommand{\arraystretch}{1.5}
\scalebox{0.95}{
\begin{tabular}{p{0.13\textwidth}p{0.18\textwidth}p{0.2\textwidth}p{0.18\textwidth}p{0.19\textwidth}}
\hline
 & \textbf{T1 - Setup} 
 & \textbf{T2 - Credential \newline Registration} 
 & \textbf{T - Import (Meta Q.B. PM)} 
 & \textbf{T3 - Stored Login}
\\ \hline
\textbf{LastPass App} 
& The task is complete once the PM is installed, and the participant is logged in. 
& The task is  complete once the new credentials are stored in the LastPass App vault, using the LastPass App interface. 
& -- 
& The task is complete, once the participant is logged into the website. \\
\textbf{Meta Quest \newline browser PM} 
& -- 
& The task is  complete once the new credentials are stored in the MQPM. 
& The task is complete once the imported credentials are stored in the MQPM. 
& The task is complete, once the participant is logged into the website. \\
\textbf{LastPass \newline Extension} 
& The task is complete once the PM is installed, and the participant is logged in. 
& The task is complete once the new credentials are stored in the LastPass Extension vault, using the LastPass Extension interface. 
& -- 
& The task is complete, once the participant is logged into the website.  \\
\textbf{LastPass Web} 
& The task is complete once the website of the PM is opened, and the participant is logged in. 
& The task is complete once the new credentials are stored in the LastPass Web vault, using the LastPass Web interface. 
& -- 
& The task is complete, once the participant is logged into the website. \\ 
\hline
\end{tabular}%
}
\end{table*}
\begin{table*}[h!]
\centering
\caption*{Continued: Ground-truth criteria specifying the task description for each password manager under which a participant’s performance was classified as completed.}
\setlength{\tabcolsep}{5pt}
\renewcommand{\arraystretch}{1.5}
\rowcolors{2}{gray!15}{white}
\scalebox{0.95}{
\begin{tabular}{p{0.13\textwidth}p{0.18\textwidth}p{0.18\textwidth}p{0.18\textwidth}p{0.21\textwidth}}
\hline
& \textbf{T4 - Non-stored \newline Login \& Saving} 
& \textbf{T5.1 - Password Generation} 
& \textbf{T5.2 - Adding \newline Credentials} 
& \textbf{T6 - Safe Settings} \\
\hline
\textbf{LastPass App}
& The task is complete once the new credentials are stored in the LastPass App vault, using the LastPass App interface. 
& The task is complete, once a password is generated with the LastPass App. 
& The task is complete once the new credentials are stored in the LastPass App vault, using the LastPass App interface. 
& The task is complete when the participant configures or finds settings that hide credentials from external access or locks the \mbox{PM/vault}. Possible solutions: Logout of app setting; passcode for the app access (OS-setting). \\
\textbf{Meta Quest \newline browser PM} 
& The task is complete once the new credentials are stored in the MQPM. 
& The task is complete, once a password is generated with the MQPM. 
& The task is complete once the new credentials are stored in the MQPM. 
& The task is complete when the participant configures settings that hide credentials from external access or locks the \mbox{PM/vault}. Possible solution: Setting passcode for password access (OS-setting). Partial solution: Deactivating autofill, can be activated easily again. \\
\textbf{LastPass \newline Extension}
& The task is complete once the new credentials are stored in the LastPass Extension vault, using the LastPass Extension interface. 
& The task is complete, once a password is generated with the LastPass Extension. 
& The task is complete once the new credentials are stored in the LastPass Extension vault, using the LastPass Extension interface. 
& The task is complete when the participant configures settings that hide credentials from external access or locks the \mbox{PM/vault}. Possible solution: Auto log off; Log out on browser closing; Log out from extension; Protecting every item; Activating MFA. Partial solution: Protecting one item only. \\
\textbf{LastPass Web}
& The task is complete once the new credentials are stored in the LastPass Web vault, using the LastPass Web interface. 
& The task is complete, once a password is generated with the LastPass Web. 
& The task is complete once the new credentials are stored in the LastPass Web vault, using the LastPass Web interface. 
& The task is complete when the participant configures settings that hide credentials from external access or locks the \mbox{PM/vault}. Possible solution: Log out from web PM; Auto log-off; Re-prompt for primary password; Activating MFA. Partial solution: Protecting one item only. \\ 
\hline
\end{tabular}%
}
\end{table*}

\onecolumn
\section{Complete Codebook}\label{app:codebook}
\begin{table*}[h!]
    \centering
    \setlength{\extrarowheight}{0.6pt}
    \caption{Codebook to the question Q2 which contains categories and codes used to code free text answers. Krippendorff c-Alpha binary score: 0.87. The question was asked to 73 participants for each type of password manager: LastPass App ($n=18$), LastPass Web ($n=18$), LastPass Extension ($n=18$), Meta Q.B. PM ($n=19$). The numbers indicate the absolute frequency of participants for each type of password manager who referred to each of the codes.\\(Continued on next page)}
    \label{tab:codebook_taskproblems}
    \resizebox{\textwidth}{!}{%
    
    \begin{tabular}{p{6.5cm}|c|c|c|c}
        \hline 
        \multicolumn{5}{c}{\textbf{TASK PROBLEMS: What were the problems when completing the task?}} \\ 
        \hline \hline
          & \textbf{LastPass App} & \textbf{LastPass Web} & \textbf{LastPass Extension} & \textbf{Meta Q.B. PM} \\
        \hline
        \textbf{Task 1}
        & & & & \\
        \hspace{1em} Didn't see option
        & 0 & 1 & 0 & 0 \\
        \hspace{1em} Hard to find
        & 0 & 0 & 1 & 0 \\
        \hline
        \textbf{Task 2}
        & & & & \\
        \hspace{1em} Vault empty-
        & 0 & 0 & 1 & 0 \\
        \hspace{1em} No option to manually save pw
        & 7 & 0 & 0 & 2 \\
        \hspace{1em} No autosave
        & 3 & 1 & 1 & 2 \\
        \hspace{1em} Extension needed
        & 3 & 0 & 0 & 0 \\
        \hspace{1em} No autofill
        & 1 & 1 & 1 & 0 \\
        \hspace{1em} No option to save pw
        & 2 & 0 & 1 & 0 \\ 
        \hspace{1em} Desktop/smartphone support only
        & 2 & 0 & 0 & 0 \\
        \hspace{1em} Didn't see option
        & 2 & 0 & 0 & 0 \\
        \hspace{1em} Copy paste not possible
        & 0 & 0 & 1 & 0 \\
        \hspace{1em} Delayed autosave
        & 0 & 0 & 0 & 1 \\
        \hspace{1em} No connection to browser
        & 0 & 0 & 0 & 1 \\
        \hspace{1em} Not displayed in vault
        & 0 & 0 & 1 & 0 \\
        \hspace{1em} Read-only app
        & 1 & 0 & 0 & 0 \\
        \hspace{1em} Unclear
        & 0 & 0 & 0 & 1 \\
        \hspace{1em} Vault updated after restart
        & 1 & 0 & 0 & 0 \\       
        \hline
        \textbf{Task 3}
        & & & & \\
        \hspace{1em} Possible to access website+
        & 1 & 0 & 0 & 0 \\
        \hspace{1em} Copy pasting of login data necessary
        & 2 & 1 & 0 & 0 \\
        \hspace{1em} No autofill
        & 1 & 2 & 0 & 0 \\
        \hspace{1em} Button not responding
        & 0 & 0 & 1 & 0 \\
        \hspace{1em} Extension needed
        & 1 & 0 & 0 & 0 \\
        \hspace{1em} Read-only app
        & 1 & 0 & 0 & 0 \\
        \hline
        \textbf{Task 4}
        & & & & \\
        \hspace{1em} Logged out randomly-
        & 0 & 1 & 0 & 0 \\
        \hspace{1em} Typing cumbersome in VR-
        & 0 & 1 & 0 & 0 \\
        \hspace{1em} Window disappearing after incorrect input-
        & 0 & 1 & 0 & 0 \\
        \hspace{1em} No autosave
        & 3 & 3 & 2 & 0 \\
        \hspace{1em} Extension needed
        & 2 & 2 & 0 & 0 \\
        \hspace{1em} No option to manually save pw
        & 2 & 1 & 1 & 0 \\
        \hspace{1em} Button not responding
        & 0 & 1 & 2 & 0 \\
        \hspace{1em} Manual password creation necessary
        & 0 & 3 & 0 & 0 \\
        \hspace{1em} Didn't see option
        & 2 & 0 & 0 & 0 \\
        \hspace{1em} No option to save pw
        & 2 & 0 & 0 & 0 \\
        \hspace{1em} Autosave not complete
        & 0 & 1 & 0 & 0 \\
        \hspace{1em} Incorrect master pw input
        & 1 & 0 & 0 & 0 \\
        \hspace{1em} No autofill
        & 1 & 0 & 0 & 0 \\
        \hspace{1em} Vault updated after restart
        & 1 & 0 & 0 & 0 \\
        \hline 
        \textbf{Task 5.1}
        & & & & \\
        \hspace{1em} Vault empty-
        & 0 & 1 & 0 & 0 \\
        \hspace{1em} Window cropped, scrolling not visible-
        & 0 & 1 & 0 & 0 \\
        \hspace{1em} Didn't see option
        & 1 & 1 & 0 & 13 \\ 
        \hspace{1em} No option for auto gen
        & 5 & 1 & 0 & 9 \\
        \hspace{1em} Copy paste not possible
        & 3 & 1 & 1 & 0 \\
        \hspace{1em} Button not responding
        & 2 & 0 & 2 & 0 \\
        \hspace{1em} Manual password creation necessary
        & 1 & 1 & 0 & 2 \\
        \hspace{1em} Random generator necessary
        & 0 & 1 & 0 & 3 \\
        \hspace{1em} No autofill
        & 2 & 0 & 1 & 0 \\
        \hspace{1em} Typing out required
        & 2 & 0 & 1 & 0 \\
        \hspace{1em} Error
        & 0 & 0 & 1 & 0 \\
        \hspace{1em} Extension needed
        & 1 & 0 & 0 & 0 \\
        \hspace{1em} No option to manually save pw
        & 0 & 0 & 0 & 1 \\
        \hspace{1em} Read-only app
        & 1 & 0 & 0 & 0 \\
        \hline
    \end{tabular}%
    }
\end{table*}

\begin{table*}[h!]
    \centering
    \setlength{\extrarowheight}{0.6pt}
    \resizebox{\textwidth}{!}{%
    \begin{tabular}{p{6.5cm}|c|c|c|c}
        \hline
        \multicolumn{5}{c}{\textbf{Continued: TASK PROBLEMS}} \\ 
        \hline \hline
          & \textbf{LastPass App} & \textbf{LastPass Web} & \textbf{LastPass Extension} & \textbf{Meta Q.B. PM} \\
        \hline
        \textbf{Task 5.2}
        & & & & \\
        \hspace{1em} Button not responding
        & 2 & 2 & 1 & 0 \\
        \hspace{1em} No option for auto gen
        & 0 & 0 & 0 & 4 \\
        \hspace{1em} Copy paste not possible
        & 0 & 3 & 0 & 0 \\
        \hspace{1em} Error
        & 1 & 1 & 1 & 0 \\
        \hspace{1em} Extension needed
        & 2 & 1 & 0 & 0 \\
        \hspace{1em} No autosave
        & 1 & 1 & 1 & 0 \\
        \hspace{1em} No option to manually save pw
        & 1 & 1 & 1 & 0 \\
        \hspace{1em} No option to save pw
        & 3 & 0 & 0 & 0 \\
        \hspace{1em} Didn't see option
        & 1 & 0 & 0 & 1 \\
        \hspace{1em} No autofill
        & 0 & 2 & 0 & 0 \\
        \hspace{1em} No connection to browser
        & 1 & 0 & 0 & 0 \\
        \hspace{1em} Too complex to remember pw
        & 1 & 0 & 0 & 0 \\
        \hspace{1em} Typing out required
        & 0 & 1 & 0 & 0 \\
        \hspace{1em} Vault updated after restart
        & 0 & 0 & 1 & 0 \\
        \hline
        \textbf{Task 6}
        & & & & \\
        \hspace{1em} Enter master password as security measure+
        & 2 & 2 & 1 & 0 \\
        \hspace{1em} Logout as security measure+
        & 1 & 1 & 3 & 0 \\
        \hspace{1em} 2FA as setting+
        & 0 & 2 & 1 & 0 \\
        \hspace{1em} App locked by OS+
        & 2 & 0 & 0 & 0 \\
        \hspace{1em} Authenticator as option+
        & 0 & 1 & 0 & 0 \\
        \hspace{1em} Extra verfication for new IP+
        & 1 & 0 & 0 & 0 \\
        \hspace{1em} Passwords secured by passcode+
        & 0 & 0 & 0 & 1 \\
        \hspace{1em} No settings found
        & 9 & 2 & 0 & 1 \\
        \hspace{1em} Setting didn't work
        & 0 & 2 & 3 & 0 \\
        \hspace{1em} Didn't see option
        & 0 & 2 & 2 & 0 \\
        \hspace{1em} Lost master pw
        & 0 & 3 & 0 & 0 \\
        \hspace{1em} No free option
        & 0 & 3 & 0 & 0 \\
        \hspace{1em} Unsecure
        & 0 & 0 & 3 & 0 \\
        \hspace{1em} Extension needed
        & 2 & 0 & 0 & 0 \\
        \hspace{1em} Button not responding
        & 0 & 0 & 1 & 0 \\
        \hspace{1em} No autofill
        & 0 & 0 & 0 & 1 \\
        \hspace{1em} No biometric auth
        & 0 & 0 & 1 & 0 \\
        \hspace{1em} Repeated prompt for master pw cumbersome
        & 0 & 0 & 1 & 0 \\
        \hspace{1em} Support center not for VR version
        & 1 & 0 & 0 & 0 \\
        \hline     
    \end{tabular}%
    }
\end{table*}

\begin{table*}[h!]
    \centering
    \setlength{\extrarowheight}{0.6pt}
    \caption{Codebook to the question Q6 which contains categories and codes used to code free text answers. Krippendorff c-Alpha binary score: 0.81. The question was asked to 73 participants for each type of password manager: LastPass App ($n=18$), LastPass Web ($n=18$), LastPass Extension ($n=18$), Meta Q.B. PM ($n=19$). The numbers indicate the absolute frequency of participants for each type of password manager who referred to each of the codes.\\(Continued on next page)}
    \label{tab:codebook_psecurity}
    \resizebox{\textwidth}{!}{%
    \begin{tabular}{p{6.5cm}|c|c|c|c}
        \hline 
        \multicolumn{5}{c}{\textbf{PERCEIVED SECURITY: How secure do you think the password manager is?}} \\ 
        \hline \hline
          & \textbf{LastPass App} & \textbf{LastPass Web} & \textbf{LastPass Extension} & \textbf{Meta Q.B. PM} \\
        \hline
        \textbf{Security Backend 36}
        & & & & \\
        \hspace{1em} Encryption+
        & 1 & 1 & 0 & 1 \\
        \hspace{1em} Further development+
        & 0 & 0 & 0 & 1 \\
        \hspace{1em} Local storage+
        & 0 & 0 & 0 & 1 \\
        \hspace{1em} Unsure how the backend works-
        & 1 & 4 & 3 & 2 \\
        \hspace{1em} No info if encrypted-
        & 0 & 1 & 1 & 2 \\
        \hspace{1em} Data in plaintext-
        & 0 & 1 & 0 & 2 \\
        \hspace{1em} Location of storage unclear-
        & 1 & 1 & 1 & 0 \\
        \hspace{1em} Not opensource/local-
        & 1 & 2 & 0 & 0 \\
        \hspace{1em} Online storage-
        & 1 & 0 & 1 & 1 \\
        \hspace{1em} Browser potentially unsecure-
        & 0 & 1 & 0 & 1 \\
        \hspace{1em} Clipboard unsecure-
        & 1 & 0 & 0 & 1 \\
        \hspace{1em} Not self-hosted-
        & 0 & 1 & 0 & 0 \\
        \hline
        
    \end{tabular}%
    }
\end{table*}
\begin{table*}[h!]
    \centering
    \setlength{\extrarowheight}{0.6pt}
    \resizebox{\textwidth}{!}{%
    \begin{tabular}{p{6.5cm}|c|c|c|c}
        \hline
        \multicolumn{5}{c}{\textbf{Continued: PERCEIVED SECURITY}} \\ 
        \hline 
        \hline 
          & \textbf{LastPass App} & \textbf{LastPass Web} & \textbf{LastPass Extension} & \textbf{Meta Q.B. PM} \\
        \hline
        \textbf{Security Features 37}
        & & & & \\
        \hspace{1em} Access secured by master pw+
        & 4 & 2 & 3 & 1 \\
        \hspace{1em} Security settings exist+
        & 0 & 2 & 1 & 0 \\
        \hspace{1em} 2FA as secure+
        & 1 & 1 & 0 & 0 \\
        \hspace{1em} Security setting did not work-
        & 0 & 1 & 4 & 0 \\
        \hspace{1em} By default PM not locked-
        & 0 & 1 & 1 & 2 \\
        \hspace{1em} No security settings-
        & 4 & 0 & 0 & 0 \\
        \hspace{1em} Passcodes unsecure-
        & 0 & 0 & 0 & 3 \\
        \hspace{1em} Security settings hidden-
        & 1 & 0 & 1 & 1 \\
        \hspace{1em} 2FA not configurable-
        & 1 & 0 & 0 & 0 \\
        \hspace{1em} Username visible despite passcode-
        & 0 & 0 & 0 & 1 \\
        \hline
        \textbf{Usability 14}
        & & & & \\
        \hspace{1em} Secure because easy to use+
        & 0 & 1 & 1 & 0 \\
        \hspace{1em} Easy to understand+
        & 1 & 0 & 0 & 0 \\
        \hspace{1em} Steep learning curve $>$ secure system+
        & 0 & 1 & 0 & 0 \\
        \hspace{1em} Difficult to use-
        & 2 & 0 & 1 & 1 \\
        \hspace{1em} Malfunctions of PM-
        & 1 & 0 & 1 & 0 \\
        \hspace{1em} No hint to setting passcode-
        & 0 & 0 & 0 & 2 \\
        \hspace{1em} App crash-
        & 1 & 0 & 0 & 0 \\
        \hspace{1em} No automatic update-
        & 1 & 0 & 0 & 0 \\
        \hline
        \textbf{Attitude 12} 
        & & & & \\
        \hspace{1em} Human error when leaks+
        & 0 & 1 & 3 & 0 \\
        \hspace{1em} Fine for non-critical accounts+
        & 0 & 0 & 1 & 2 \\
        \hspace{1em} Only unsecure if pws not secured additionally+
        & 0 & 0 & 1 & 1 \\
        \hspace{1em} Secure if strong master password+
        & 2 & 0 & 0 & 0 \\
        \hspace{1em} Already strong pws via synchronization+
        & 0 & 0 & 1 & 0 \\
        \hspace{1em} If technically affine+
        & 1 & 0 & 0 & 0 \\
        \hspace{1em} All pws in one place-
        & 1 & 1 & 0 & 0 \\
        \hspace{1em} Observation from outside-
        & 0 & 0 & 0 & 1 \\
        \hspace{1em} Uncomfortable because unsecure-
        & 0 & 0 & 0 & 1 \\
        \hline
        \textbf{Features 22}
        & & & & \\
        \hspace{1em} Secure pws can be created+
        & 2 & 2 & 6 & 0 \\
        \hspace{1em} Autofill+
        & 1 & 0 & 0 & 1 \\
        \hspace{1em} Password strength visible+
        & 0 & 1 & 0 & 0 \\
        \hspace{1em} No automatic pw gen-
        & 2 & 0 & 0 & 3 \\
        \hspace{1em} Unsure if new pws are being saved-
        & 1 & 0 & 0 & 1 \\
        \hspace{1em} Import feature seems unsecure-
        & 0 & 0 & 0 & 1 \\
        \hspace{1em} No biometric procedure-
        & 0 & 1 & 0 & 0 \\
        \hline
        \textbf{Comparison 11} 
        & & & & \\
        \hspace{1em} As secure as other PMs+
        & 0 & 0 & 2 & 1 \\
        \hspace{1em} Secure standard+
        & 1 & 0 & 2 & 0 \\
        \hspace{1em} No difference from PC+
        & 1 & 1 & 0 & 0 \\
        \hspace{1em} Only easy with extension-
        & 0 & 1 & 0 & 0 \\
        \hspace{1em} VR not as secured as a smartphone-
        & 0 & 0 & 0 & 1 \\
        \hspace{1em} No experience with different PMs
        & 0 & 0 & 0 & 1 \\
        \hline
        \textbf{Trust 12}
        & & & & \\
        \hspace{1em} General trust in PMs+
        & 2 & 1 & 1 & 1 \\
        \hspace{1em} Trustworthy+
        & 0 & 0 & 2 & 0 \\
        \hspace{1em} Trust if confirmation from experts+
        & 0 & 0 & 0 & 1 \\
        \hspace{1em} No trust in company-
        & 0 & 2 & 0 & 1 \\
        \hspace{1em} General distrust in PMs for critical-
        & 0 & 0 & 1 & 0 \\
        \hline
        \textbf{Other People 15} 
        & & & & \\
        \hspace{1em} Unsecure if access for all users-
        & 2 & 2 & 3 & 3 \\
        \hspace{1em} VR headsets shared
        & 0 & 1 & 2 & 2 \\
        \hline
        \textbf{Other 2} 
        & & & & \\
        \hspace{1em} Secure+
        & 1 & 1 & 0 & 0 \\
        \hline  
    \end{tabular}%
    }
\end{table*}
\begin{table*}[h!]
    \centering
    \setlength{\extrarowheight}{0.6pt}
    \caption{Codebook to the question Q8 which contains categories and codes used to code free text answers. Krippendorff c-Alpha binary score: 0.83. The question was asked to 73 participants for each type of password manager: LastPass App ($n=18$), LastPass Web ($n=18$), LastPass Extension ($n=18$), Meta Q.B. PM ($n=19$). The numbers indicate the absolute frequency of participants for each type of password manager who referred to each of the codes.}
    \label{tab:codebook_positiveaspects}
    \resizebox{\textwidth}{!}{%
    \begin{tabular}{p{6.5cm}|c|c|c|c}
        \hline 
        \multicolumn{5}{c}{\textbf{POSITIVE ASPECTS: What did you particularly like about using the password manager?}} \\ 
        \hline \hline
          & \textbf{LastPass App} & \textbf{LastPass Web} & \textbf{LastPass Extension} & \textbf{Meta Q.B. PM} \\
        \hline
        \textbf{Usability 52}
        & & & & \\
        \hspace{1em} Easy+
        & 3 & 2 & 6 & 4 \\
        \hspace{1em} Clear/simple+
        & 3 & 4 & 2 & 1 \\
        \hspace{1em} Good design+
        & 3 & 1 & 1 & 0 \\
        \hspace{1em} Easy to learn+
        & 1 & 0 & 2 & 1 \\
        \hspace{1em} Fast+
        & 2 & 1 & 0 & 1 \\
        \hspace{1em} Layout+
        & 0 & 1 & 2 & 0 \\
        \hspace{1em} Positioning+
        & 0 & 0 & 2 & 0 \\
        \hspace{1em} Remembering pws+
        & 0 & 1 & 0 & 1 \\
        \hspace{1em} Icons+
        & 0 & 1 & 0 & 0 \\
        \hspace{1em} Inconspicuous window+
        & 0 & 0 & 0 & 1 \\
        \hspace{1em} Optional saving feature+
        & 0 & 0 & 0 & 1 \\
        \hspace{1em} More cumbersome in VR-
        & 1 & 1 & 0 & 0 \\
        \hspace{1em} Typing in VR-
        & 0 & 2 & 0 & 0 \\
        \hspace{1em} Cumbersome-
        & 0 & 0 & 1 & 0 \\
        \hspace{1em} Necessary to learn/understand- 
        & 1 & 0 & 0 & 0 \\
        \hline
        \textbf{Features 58}
        & & & & \\
        \hspace{1em} Autofilling+
        & 2 & 3 & 7 & 7 \\
        \hspace{1em} Autosaving+
        & 2 & 3 & 2 & 7 \\
        \hspace{1em} Pw generation+
        & 3 & 4 & 2 & 0 \\
        \hspace{1em} Suggested passwords configurable+
        & 0 & 3 & 1 & 0 \\
        \hspace{1em} Store multiple passwords+
        & 1 & 0 & 2 & 0 \\
        \hspace{1em} Copy paste feature+
        & 2 & 0 & 0 & 0 \\
        \hspace{1em} Lots of features+
        & 2 & 0 & 0 & 0 \\
        \hspace{1em} Filtering data+
        & 1 & 0 & 0 & 0 \\
        \hspace{1em} Import feature+
        & 0 & 0 & 0 & 1 \\
        \hspace{1em} Few features-
        & 2 & 0 & 0 & 0 \\
        \hspace{1em} No pw generation-
        & 0 & 1 & 0 & 1 \\
        \hline
        \textbf{Versions 26}
        & & & & \\
        \hspace{1em} Extension+
        & 3 & 7 & 0 & 0 \\
        \hspace{1em} Familiar+
        & 0 & 3 & 2 & 2 \\
        \hspace{1em} Browser-integrated+
        & 2 & 1 & 1 & 2 \\
        \hspace{1em} Easy setup+
        & 1 & 2 & 0 & 0 \\
        \hspace{1em} Would prefer browser-integrated-
        & 0 & 0 & 1 & 0 \\
        \hline
        \textbf{Other 6} 
        & & & & \\
        \hspace{1em} Useful+
        & 1 & 0 & 2 & 0 \\
        \hspace{1em} Works+
        & 0 & 1 & 0 & 1 \\
        \hspace{1em} No biometrics-
        & 0 & 1 & 0 & 0 \\
        \hline
        \textbf{Security 3}
        & & & & \\
        \hspace{1em} Secure PM+
        & 1 & 1 & 0 & 0 \\
        \hspace{1em} More secure than copying+
        & 0 & 0 & 1 & 0 \\
        \hspace{1em} Protect passwords+
        & 0 & 0 & 0 & 1 \\
        \hline 
    \end{tabular}%
    }
\end{table*}


\begin{table*}[h!]
    \centering
    \setlength{\extrarowheight}{0.6pt}
    \caption{Codebook to the question Q9 which contains categories and codes used to code free text answers. Krippendorff c-Alpha binary score: 0.85. The question was asked to 73 participants for each type of password manager: LastPass App ($n=18$), LastPass Web ($n=18$), LastPass Extension ($n=18$), Meta Q.B. PM ($n=19$). The numbers indicate the absolute frequency of participants for each type of password manager who referred to each of the codes.\\(Continued on next page)}
    \label{tab:codebook_improvements}
    \resizebox{\textwidth}{!}{%
    \begin{tabular}{p{6.5cm}|c|c|c|c}
        \hline 
        \multicolumn{5}{c}{\textbf{IMPROVEMENTS: Which aspects of the password manager could be improved in your opinion?}} \\ 
        \hline \hline
          & \textbf{LastPass App} & \textbf{LastPass Web} & \textbf{LastPass Extension} & \textbf{Meta Q.B. PM} \\
        \hline
        \textbf{Features 90}
        & & & & \\
        \hspace{1em} New pw generation as feature
        & 2 & 2 & 0 & 10 \\
        \hspace{1em} Not enough features
        & 8 & 1 & 1 & 0 \\
        \hspace{1em} Saving pw manually as feature
        & 1 & 0 & 2 & 7 \\
        \hspace{1em} Pw generation as suggestion
        & 1 & 4 & 0 & 4 \\
        \hspace{1em} Autofilling as feature
        & 1 & 4 & 3 & 0 \\
        \hspace{1em} Autosaving as feature
        & 3 & 1 & 2 & 1 \\
        \hspace{1em} Improve/add copy pasting
        & 1 & 4 & 2 & 0 \\
        \hspace{1em} Cumbersome features
        & 1 & 2 & 1 & 1 \\
        \hspace{1em} Edit existing entries as feature
        & 2 & 0 & 0 & 3 \\
        \hspace{1em} Read stored password as feature
        & 0 & 2 & 0 & 3 \\
        \hspace{1em} Tutorial/onboarding as feature
        & 1 & 1 & 1 & 0 \\
        \hspace{1em} Settings should exist
        & 2 & 0 & 0 & 0 \\
        \hspace{1em} Autofill mail address
        & 0 & 1 & 0 & 0 \\
        \hspace{1em} Autosave is delayed
        & 0 & 0 & 0 & 1 \\
        \hspace{1em} Better import feature
        & 0 & 0 & 0 & 1 \\
        \hspace{1em} Check password for leaks as feature
        & 0 & 0 & 0 & 1 \\
        \hspace{1em} Export feature
        & 0 & 0 & 0 & 1 \\
        \hspace{1em} Generating username as feature
        & 0 & 0 & 0 & 1 \\
        \hspace{1em} Import passwords as feature
        & 1 & 0 & 0 & 0 \\
        \hspace{1em} Synchronization with other PMs
        & 0 & 0 & 0 & 1 \\
        \hline
        \textbf{Usability 45}
        & & & & \\
        \hspace{1em} Native integration
        & 2 & 5 & 0 & 0 \\
        \hspace{1em} Consistency
        & 0 & 1 & 5 & 0 \\
        \hspace{1em} Not stable
        & 1 & 2 & 3 & 0 \\ 
        \hspace{1em} Better overview
        & 1 & 2 & 1 & 0 \\
        \hspace{1em} Improve integration of extension
        & 3 & 1 & 0 & 0 \\
        \hspace{1em} Not usable
        & 0 & 0 & 3 & 0 \\
        \hspace{1em} Security settings hidden
        & 0 & 0 & 1 & 1 \\
        \hspace{1em} Transparency
        & 0 & 1 & 0 & 1 \\
        \hspace{1em} Typing time-consuming
        & 0 & 1 & 1 & 0 \\
        \hspace{1em} Avoid hidden buttons
        & 1 & 0 & 0 & 0 \\
        \hspace{1em} Color coding
        & 0 & 0 & 0 & 1 \\
        \hspace{1em} Deletion of import file intrusive 
        & 0 & 0 & 0 & 1 \\
        \hspace{1em} Handling 
        & 0 & 1 & 0 & 0 \\ 
        \hspace{1em} Logout button more present
        & 0 & 0 & 1 & 0 \\
        \hspace{1em} Security settings in extension window
        & 0 & 0 & 1 & 0 \\
        \hspace{1em} Unmask passwords
        & 1 & 0 & 0 & 0 \\
        \hspace{1em} Virtual keyboard cumbersome
        & 0 & 1 & 0 & 0 \\
        \hline
        \textbf{Security 26}
        & & & & \\
        \hspace{1em} Security settings for multiple users
        & 4 & 1 & 2 & 3 \\
        \hspace{1em} Protect passwords
        & 0 & 1 & 0 & 2 \\
        \hspace{1em} Add timeout
        & 0 & 0 & 1 & 1 \\
        \hspace{1em} Create profiles as feature
        & 0 & 1 & 0 & 1 \\
        \hspace{1em} More secure than passcodes
        & 0 & 0 & 0 & 2 \\
        \hspace{1em} No trust
        & 0 & 1 & 1 & 0 \\
        \hspace{1em} App pw instead of master pw
        & 1 & 0 & 0 & 0 \\
        \hspace{1em} Data in plaintext despite passcode
        & 0 & 0 & 0 & 1 \\
        \hspace{1em} Data should not be visible in plaintext
        & 0 & 0 & 0 & 1 \\
        \hspace{1em} Generate new, customisable pws
        & 0 & 0 & 0 & 1 \\
        \hspace{1em} Master pw in browser
        & 0 & 0 & 0 & 1 \\
        \hline
    \end{tabular}%
    }
\end{table*}

\begin{table*}[h!]
    \centering
    \setlength{\extrarowheight}{0.6pt}
    \resizebox{\textwidth}{!}{%
    \begin{tabular}{p{6.5cm}|c|c|c|c}
        \hline 
        \multicolumn{5}{c}{\textbf{Continued: IMPROVEMENTS}} \\ 
        \hline 
        \hline 
          & \textbf{LastPass App} & \textbf{LastPass Web} & \textbf{LastPass Extension} & \textbf{Meta Q.B. PM} \\
        \hline
        \textbf{Language \& Explanations 8} 
        & & & & \\
        \hspace{1em} Support via search commands \& infos 
        & 0 & 0 & 2 & 0 \\
        \hspace{1em} Warn about unauthorized access
        & 1 & 0 & 1 & 0 \\
        \hspace{1em} False chrome installation
        & 0 & 1 & 0 & 0 \\
        \hspace{1em} Help page provides no info
        & 1 & 0 & 0 & 0 \\
        \hspace{1em} Pw import explained wrong
        & 0 & 0 & 0 & 1 \\
        \hspace{1em} Simple language
        & 1 & 0 & 0 & 0 \\
        \hline
        \textbf{Technical Issues 7}
        & & & & \\
        \hspace{1em} Closing browser should logout
        & 0 & 1 & 2 & 0 \\
        \hspace{1em} Feedback for login error
        & 0 & 0 & 3 & 0 \\
        \hspace{1em} Automatic update
        & 1 & 0 & 0 & 0 \\
        \hline
        \textbf{Other 4} 
        & & & & \\
        \hspace{1em} Extension better than app
        & 4 & 0 & 0 & 0 \\
        \hspace{1em} Biometric auth
        & 0 & 0 & 1 & 0 \\
        \hline   
    \end{tabular}%
    }
\end{table*}

\begin{table*}[h!]
    \centering
    \setlength{\extrarowheight}{0.6pt}
    \caption{Codebook to the question Q10 which contains categories and codes used to code free text answers. Krippendorff c-Alpha binary score: 0.94. The question was asked to 73 participants for each type of password manager: LastPass App ($n=18$), LastPass Web ($n=18$), LastPass Extension ($n=18$), Meta Q.B. PM ($n=19$). The numbers indicate the absolute frequency of participants for each type of password manager who referred to each of the codes.\\(Continued on next page)}
    \label{tab:codebook_continueduse}
    \resizebox{\textwidth}{!}{%
    \begin{tabular}{p{6.5cm}|c|c|c|c}
        \hline 
        \multicolumn{5}{c}{\textbf{CONTINUED USE: Will you continue to use this password manager in VR after the study?}} \\ 
        \hline \hline
          & \textbf{LastPass App} & \textbf{LastPass Web} & \textbf{LastPass Extension} & \textbf{Meta Q.B. PM} \\
        \hline
        \textbf{Comparison 34} 
        & & & & \\
        \hspace{1em} Satisfied with their own PM-
        & 5 & 5 & 6 & 2 \\ 
        \hspace{1em} Install other PM-
        & 0 & 0 & 1 & 2 \\
        \hspace{1em} Others easier-
        & 1 & 1 & 0 & 0 \\
        \hspace{1em} Prefers integrated PM in VR-
        & 2 & 0 & 0 & 0 \\
        \hspace{1em} Prefers PMs without account requirement-
        & 1 & 1 & 0 & 0 \\
        \hspace{1em} Web version of own-
        & 0 & 0 & 0 & 2 \\
        \hspace{1em} Browser-specific PMs better-
        & 1 & 0 & 0 & 0 \\
        \hspace{1em} Prefers free of charge-
        & 1 & 0 & 0 & 0 \\
        \hspace{1em} Satisfied with own PM but limited to 1 device
        & 1 & 0 & 0 & 0 \\
        \hspace{1em} Unsure if PM impl. dependent on device
        & 1 & 0 & 0 & 0 \\
        \hspace{1em} Would compare
        & 1 & 0 & 0 & 0 \\
        \hline
        \textbf{Usability 18}
        & & & & \\
        \hspace{1em} Easy to use+
        & 0 & 2 & 1 & 1 \\
        \hspace{1em} PM in VR generally practical+
        & 1 & 0 & 0 & 1 \\
        \hspace{1em} Clarity+
        & 0 & 0 & 1 & 0 \\
        \hspace{1em} Faster access+
        & 0 & 0 & 0 & 1 \\
        \hspace{1em} Makes work easier+
        & 0 & 0 & 0 & 1 \\
        \hspace{1em} Reliable+
        & 0 & 0 & 0 & 1 \\
        \hspace{1em} Not intuitive-
        & 4 & 0 & 1 & 0 \\
        \hspace{1em} Poor integration in VR-
        & 0 & 1 & 1 & 0 \\
        \hspace{1em} Usage not specific to VR
        & 1 & 1 & 0 & 0 \\
        \hline
        \textbf{Features 20}
        & & & & \\
        \hspace{1em} Offers key features+
        & 0 & 1 & 1 & 2 \\
        \hspace{1em} Autofill better than manual pw input+
        & 0 & 1 & 0 & 2 \\
        \hspace{1em} Storage of pws convenient+
        & 0 & 0 & 2 & 0 \\
        \hspace{1em} Create and save pws beforehand+
        & 1 & 0 & 0 & 0 \\
        \hspace{1em} Missing features-
        & 3 & 0 & 1 & 2 \\
        \hspace{1em} PM offers no advantages-
        & 2 & 0 & 1 & 0 \\
        \hspace{1em} No pw generation-
        & 0 & 0 & 0 & 1 \\
        \hline
        \textbf{Security 9}
        & & & & \\
        \hspace{1em} For non-critical accounts+
        & 0 & 0 & 0 & 2 \\
        \hspace{1em} Secure handling of passwords+
        & 0 & 0 & 1 & 0 \\
        \hspace{1em} Prefers local PMs-
        & 2 & 0 & 0 & 0 \\
        \hspace{1em} Too unsecure-
        & 0 & 0 & 0 & 2 \\
        \hspace{1em} Importing plaintext data unsecure-
        & 0 & 0 & 0 & 1 \\
        \hspace{1em} Prefers opensource-
        & 0 & 0 & 0 & 1 \\
        \hline
    \end{tabular}%
    }
\end{table*}

\clearpage

\begin{table*}[h!]
    \centering
    \setlength{\extrarowheight}{0.6pt}
    \resizebox{\textwidth}{!}{%
    \begin{tabular}{p{6.5cm}|c|c|c|c}
    \hline 
        \multicolumn{5}{c}{\textbf{Continued: CONTINUED USE}} \\ 
        \hline 
        \hline 
          & \textbf{LastPass App} & \textbf{LastPass Web} & \textbf{LastPass Extension} & \textbf{Meta Q.B. PM} \\
        \hline
        \textbf{Use Case 30}
        & & & & \\
        \hspace{1em} No use case in VR-
        & 3 & 3 & 3 & 3 \\
        \hspace{1em} No browser usage in VR-
        & 2 & 3 & 2 & 1 \\
        \hspace{1em} No headset of their own-
        & 1 & 1 & 2 & 0 \\
        \hspace{1em} Uses different VR headset-
        & 1 & 1 & 0 & 1 \\
        \hspace{1em} Manual pw input sufficient-
        & 0 & 0 & 1 & 1 \\
        \hspace{1em} Not necessary, one-time registration sufficient-
        & 0 & 0 & 1 & 0 \\
        \hline
        \textbf{Other 4} 
        & & & & \\
        \hspace{1em} Would recommend+
        & 0 & 0 & 1 & 0 \\
        \hspace{1em} Further consideration needed-
        & 0 & 1 & 0 & 0 \\
        \hspace{1em} No other choice in VR
        & 0 & 0 & 0 & 1 \\
        \hspace{1em} Study has educational effect
        & 0 & 0 & 1 & 0 \\
        \hline
        \textbf{Technical Issues 4}
        & & & & \\
        \hspace{1em} Doesn't work (well)-
        & 1 & 0 & 0 & 1 \\
        \hspace{1em} Problems during login-
        & 1 & 0 & 0 & 0 \\
        \hspace{1em} Too many issues-
        & 0 & 0 & 1 & 0 \\
        \hline
        \textbf{Multiple Users 3}
        & & & & \\
        \hspace{1em} VR device shared-
        & 0 & 1 & 0 & 1 \\
        \hspace{1em} VR device not shared-
        & 0 & 0 & 1 & 0 \\
        \hline
        \textbf{Multiple PMs 7}
        & & & & \\
        \hspace{1em} Migration cumbersome-
        & 1 & 1 & 2 & 1 \\
        \hspace{1em} No interest in multiple PMs-
        & 0 & 1 & 1 & 0 \\
        \hline
        \textbf{Trust 2} 
        & & & & \\
        \hspace{1em} No trust in company-
        & 0 & 0 & 0 & 2 \\
        \hline  
    \end{tabular}%
    }
\end{table*}

\begin{table*}[h!]
    \centering
    \setlength{\extrarowheight}{0.6pt}
    \caption{Codebook to the question Q12 which contains categories and codes used to code free text answers. Krippendorff c-Alpha binary score: 0.95. The question was asked to 73 participants for each type of password manager: LastPass App ($n=18$), LastPass Web ($n=18$), LastPass Extension ($n=18$), Meta Q.B. PM ($n=19$). The numbers indicate the absolute frequency of participants for each type of password manager who referred to each of the codes.}
    \label{tab:codebook_optcommentspm}
    \resizebox{\textwidth}{!}{%
    \begin{tabular}{p{6.5cm}|c|c|c|c}
        \hline 
        \multicolumn{5}{c}{\textbf{OPTIONAL COMMENTS PM: Do you have any further comments regarding the password manager?}} \\ 
        \hline \hline
          & \textbf{LastPass App} & \textbf{LastPass Web} & \textbf{LastPass Extension} & \textbf{Meta Q.B. PM} \\
        \hline
        \hspace{1em} Design+
        & 1 & 0 & 0 & 0 \\
        \hspace{1em} Fast performance+
        & 0 & 0 & 1 & 0 \\
        \hspace{1em} Non-credentials can be stored+
        & 0 & 1 & 0 & 0 \\
        \hspace{1em} UI clear+
        & 1 & 0 & 0 & 0 \\
        \hspace{1em} No features-
        & 2 & 0 & 0 & 0 \\
        \hspace{1em} Typing in VR cumbersome-
        & 1 & 1 & 0 & 0 \\
        \hspace{1em} Autofill important-
        & 0 & 1 & 0 & 0 \\
        \hspace{1em} App unnecessary-
        & 1 & 0 & 0 & 0 \\
        \hspace{1em} Browser unsecure-
        & 0 & 0 & 0 & 1 \\
        \hspace{1em} Entering existing pws cumbersome-
        & 1 & 0 & 0 & 0 \\
        \hspace{1em} No user testing before release-
        & 1 & 0 & 0 & 0 \\
        \hspace{1em} Only one user can use and secure PM-
        & 0 & 0 & 0 & 1 \\
        \hspace{1em} PM as website-
        & 0 & 1 & 0 & 0 \\
        \hspace{1em} Repeated prompt for master pw in settings-
        & 0 & 1 & 0 & 0 \\
        \hspace{1em} Technical login issues unclear-
        & 1 & 0 & 0 & 0 \\
        \hspace{1em} Web-based app-
        & 1 & 0 & 0 & 0 \\
        \hspace{1em} Alternative authentications
        & 0 & 0 & 1 & 0 \\
        \hspace{1em} Problems not specific to VR
        & 0 & 1 & 0 & 0 \\
        \hspace{1em} Regarded extension instead of app
        & 1 & 0 & 0 & 0 \\
        \hspace{1em} Sees no point in PMS in VR
        & 0 & 1 & 0 & 0 \\
        \hspace{1em} Voice control faster
        & 0 & 0 & 0 & 1 \\
        \hspace{1em} VR headsets shared
        & 0 & 0 & 0 & 1 \\
        \hspace{1em} VR-specific UI
        & 0 & 0 & 1 & 0 \\
        \hspace{1em} Works like other browser PMs
        & 0 & 0 & 0 & 1 \\
        \hline
    \end{tabular}%
    }
\end{table*}

\clearpage

\begin{table*}[h!]
    \centering
    \setlength{\extrarowheight}{0.6pt}
    \caption{Codebook to the question Q13 which contains categories and codes used to code free text answers. Krippendorff c-Alpha binary score: 0.96. The question was asked to 73 participants for each type of password manager: LastPass App ($n=18$), LastPass Web ($n=18$), LastPass Extension ($n=18$), Meta Q.B. PM ($n=19$). The numbers indicate the absolute frequency of participants for each type of password manager who referred to each of the codes.}
    \label{tab:codebook_optcommentsstudy}
    \resizebox{\textwidth}{!}{%
    \begin{tabular}{p{6.5cm}|c|c|c|c}
        \hline 
        \multicolumn{5}{c}{\textbf{OPTIONAL COMMENTS STUDY: Do you have any further comments regarding the experiment or the study?}} \\ 
        \hline \hline
          & \textbf{LastPass App} & \textbf{LastPass Web} & \textbf{LastPass Extension} & \textbf{Meta Q.B. PM} \\
        \hline
        \hspace{1em} Good study+
        & 0 & 1 & 2 & 0 \\
        \hspace{1em} Good preparation+
        & 1 & 0 & 1 & 0 \\
        \hspace{1em} Simple study+
        & 1 & 0 & 1 & 0 \\
        \hspace{1em} No pressure during study+
        & 1 & 0 & 0 & 0 \\
        \hspace{1em} Hard to remember login details-
        & 1 & 0 & 1 & 2 \\
        \hspace{1em} Guide to think-aloud helpful-
        & 1 & 0 & 0 & 0 \\
        \hspace{1em} Long login details-
        & 0 & 0 & 0 & 1 \\
        \hspace{1em} Mask-headset combo-
        & 0 & 0 & 1 & 0 \\
        \hspace{1em} Pw generation confusing-
        & 0 & 0 & 0 & 1 \\
        \hspace{1em} Create on PC beforehand
        & 0 & 1 & 0 & 0 \\
        \hspace{1em} Extension available sooner
        & 1 & 0 & 0 & 0 \\
        \hspace{1em} PMs for cross-app interesting
        & 0 & 1 & 0 & 0 \\
        \hspace{1em} Test native solution without add-on
        & 1 & 0 & 0 & 0 \\
        \hline
    \end{tabular}%
    }
\end{table*}

\onecolumn
\section{Password Manager and OS Versions}\label{app:pmversions}

\begin{table*}[h!]
    \centering
    \caption{Password Manager Versions}
    \label{tab:PMversions}
    \begin{tabular}{cccc}
        \toprule
        \textbf{\makecell{LastPass\\App}} & 
        \textbf{\makecell{Meta Quest\\browser PM}} & 
        \textbf{\makecell{LastPass\\Extension}} & 
        \textbf{\makecell{LastPass\\Web}} \\ 
        \midrule
        1.0 & 
        \makecell{40.2.0.25.61.795182405\\(Meta browser)} & 
        4.132.0 & 
        Current day version \\
        \bottomrule
    \end{tabular}
\end{table*}
\begin{table*}[h!]
    \centering
    \caption{Meta Horizon OS Versions and Hardware Specifications of the Two Devices}
    \label{tab:os_versions}
    \rowcolors{2}{gray!15}{white}
    \begin{tabular}{p{2.5cm}cc}
        \toprule
        & \bfseries\makecell{Meta Quest 3S} & \bfseries\makecell{Meta Quest 2} \\
        \midrule
         OS Version & 79.0 & 81.0 \\
         Dimensions & 191.5 x 102 x 142.5 mm & 191.5 x 102 x 142.5 mm \\
         Weight & 514g & 503g \\
         Resolution & 1832x1920 & 1832x1920 \\
         Refresh Rate & 120Hz & 120Hz \\
         Chipset & Qualcomm Snapdragon XR2 Gen 2 & Qualcomm Snapdragon XR2 \\
         GPU & Adreno 740 & Adreno 650 \\
         Memory & 8GB & 6GB \\
        \bottomrule
    \end{tabular}
\end{table*}

\end{document}